%% file: paper.tex
\documentclass[pdflatex,sn-nature,iicol]{sn-jnl}

\usepackage{graphicx}
\usepackage{booktabs}
\usepackage{amsmath,amssymb}
\usepackage{hyperref}

\usepackage{ragged2e}

\title[Localized Star Formation Suppression]{Spatially resolved evidence for localized negative feedback from a low-luminosity AGN}

\author*[1]{\fnm{Rogemar A.} \sur{Riffel}}\email{rogemar@ufsm.br}

\affil*[1]{\orgdiv{Departmento de Física, Centro de Ciências Naturais e Exatas},
\orgname{Universidade Federal de Santa Maria},
\orgaddress{Av. Roraima 1000, 97105-900,
\city{Santa Maria, RS},
\country{Brazil}}}

\abstract{
A major focus of modern astrophysics is understanding how galaxies stop forming stars and evolve into quiescent systems \citep{Peng10,conselice14,Somerville15}. Feedback from active galactic nuclei (AGNs), through the coupling of radiation or radiation-driven outflows with the interstellar medium, is widely invoked as a primary quenching mechanism in massive galaxies \cite{Silk98,DiMatteo05,Fabian12}, although this radiative mode is generally assumed to operate efficiently only in luminous AGNs \cite{King03,Hopkins10,Harrison24}. 
However, the mismatch between the short variability timescales of AGN activity ($\sim10^{4}$--$10^{7}$ yr) \cite{McNamara07,Novak11,Schawinski15} and the longer timescales traced by star formation indicators ($\sim10^{7}$--$10^{8}$ yr) \cite{Kennicutt12,Hickox12} makes it elusive to directly observe AGN feedback in the act of suppressing star formation \cite{Hickox14}.
Here, we present spatially resolved evidence for localized suppression of star formation associated with a low-luminosity AGN in the nearby galaxy NGC\,4303. Using high-resolution multiwavelength observations from HST, JWST, ALMA, VLT/MUSE, and VLT/SINFONI, we resolve the AGN-associated ionized-gas outflow and the circumnuclear star-forming ring on scales of a few hundred parsecs. We find that the mean H$\alpha$-based star formation rate in the portions of the ring overlapping the projected outflow bicone is 40--45\% lower than in regions outside the bicone. This localized reduction is not explained by the observed spatial distribution of extinction, while comparisons with outflow kinematics and gas-excitation diagnostics do not uniquely distinguish between mechanical interaction and the AGN radiation field.
These results establish a spatially resolved association between a low-luminosity AGN outflow and reduced circumnuclear star formation, suggesting that localized negative feedback can occur even in relatively weak AGNs. They highlight the potential role of low-luminosity AGNs in regulating star formation in galaxy nuclei and motivate further investigations of how this localized effect contributes to the long-term evolution of galaxies \cite{Beckmann17,Scharre24,Gatto24}.
}


\begin{document}

\maketitle

\input{artdef.tex}

%
%
%
%
%

\section{Introduction}


Supermassive black holes (SMBHs) are ubiquitous in massive galaxies and are believed to co-evolve with their host galaxies via the coupled assembly of SMBH mass and host-galaxy stellar mass \cite{magorrian98,gebhardt00,ferrarese&merritt00,kormendy13,Madau14}.
The growth of black holes is fueled by gas accretion, a process that requires gas to be transported from galactic scales to the central regions of galaxies through mechanisms that remove angular momentum, enabling the buildup of circumnuclear gas reservoirs \cite{storchi-bergmann19}.
The same gas reservoir may also fuel star formation, giving rise to the so-called active galactic nucleus (AGN)--starburst connection \cite{Perry85,Terlevich85,Norman88}, a link supported by the frequent coexistence of AGN and young stellar populations in galaxy centers \cite{Diniz17,Mallmann18,Rogerio23}.
On scales of hundreds of parsecs, many galaxies exhibit prominent circumnuclear star-forming rings, structures commonly associated with dynamical resonances driven by bars and other non-axisymmetric perturbations \cite{Combes85,Buta96,Cameron10,Li15}. These rings are thought to actively modulate gas inflow and may constitute an intermediate stage linking large-scale gas transport to nuclear fueling \cite{Heller94,Kim17}. 

 As gas accumulates in the central regions and fuels nuclear activity, the resulting AGN can inject vast amounts of energy back into its host galaxy.  This feedback is now believed to play a fundamental role in shaping galaxy evolution and is considered a key ingredient in cosmological simulations \cite{weinberger17,Harrison24}.
Without it, models produce overly massive galaxies and fail to quench star formation efficiently \cite{DiMatteo05,Somerville15}.
AGN feedback operates through several channels, including relativistic jets launched from the inner accretion disc, massive winds driven from its outer regions, and intense radiation produced by the hot gas in the disc or its corona \cite{elvis00,ciotti10}.
These outflows and strong radiation fields can inject turbulence and shocks into the interstellar medium, heating or dispersing the dense molecular gas needed for star formation and thus suppressing gas cooling and condensation \cite{Fabian12,Rogemar_26_MIRI}.
Thus, the balance between these energetic outflows and the available gas reservoir may therefore strongly influence a galaxy's star-forming potential.
Indeed, although some studies have shown that AGN feedback can efficiently deplete the central cold gas reservoir \citep{Ellison21,Bertola24,garcia-burillo24}, direct causal evidence that AGN radiation or outflows actively suppress star formation remains elusive.
This observational difficulty arises largely because AGN episodes are relatively short-lived compared to the timescales traced by conventional star-formation (SF) indicators, making it challenging to directly observe galaxies during the brief phase in which strong AGN feedback and SF quenching occur simultaneously \cite{McNamara07,Novak11,Schawinski15,Kennicutt12,Hickox12}.

Here, we present spatially resolved evidence for localized suppression of circumnuclear star formation associated with an AGN-driven outflow in the nearby barred spiral galaxy NGC~4303.  Using multiwavelength observations from the \textit{Hubble Space Telescope} (HST), \textit{James Webb Space Telescope} (JWST), \textit{Atacama Large Millimeter/submillimeter Array} (ALMA), and the \textit{Very Large Telescope} (VLT), we obtain a comprehensive view of the interplay between nuclear activity, molecular gas, and star formation on circumnuclear scales.  We test whether the spatial distribution of SF is systematically suppressed in regions affected by the AGN-driven outflow, while the ionized-gas kinematics and excitation provide evidence for an AGN origin of the outflow.
NGC~4303 is located at a distance of 16.47~Mpc \cite{Markham26}. Its nucleus hosts both a low-luminosity AGN and a star cluster with an age of $\sim$4~Myr, as inferred from UV spectral energy distribution fitting \cite{Colina02}, and a stellar mass of $\sim10^{5}\,M_{\odot}$ \cite{Rogemar_N4303}.  The total X-ray luminosity of the nuclear core is $L_{\mathrm{X}}\approx1.5\times10^{39}\,\mathrm{erg\,s^{-1}}$  \cite{Jimenez03}. Adopting a bolometric correction of $L_{\mathrm{bol}}/L_{\mathrm{X}}\approx16$, appropriate for low-luminosity AGNs  \cite{Ho08}, yields an estimated bolometric luminosity of $L_{\mathrm{bol}}\approx2.4\times10^{40}\,\mathrm{erg\,s^{-1}}$, within the range observed in LINERs and low-luminosity Seyfert galaxies and at least five orders of magnitude below the luminosities typical of powerful quasars  \cite{Ho08,Hickox18}. The central SMBH mass is estimated to be $M_{\mathrm{BH}}=5.0^{+0.87}_{-2.26}\times10^{6}\,M_{\odot}$ based on HST/STIS measurements of the nuclear ionized-gas kinematics  \cite{Pastorini07}. This mass, together with the estimated bolometric luminosity, implies an Eddington ratio of $\lambda_{\mathrm{Edd}}\sim4\times10^{-5}$, indicating that the SMBH is accreting at a very small fraction of its Eddington limit, as expected for a low-luminosity AGN  \cite{Ho08}. This study provides a spatially resolved view of the suppression of circumnuclear star formation associated with AGN activity on scales of tens to hundreds of parsecs. In the following section, we present our results and discuss the evidence for AGN-driven suppression of star formation in NGC~4303.

\section{Results}

\begin{figure*}[t]
\centering
\includegraphics[width=0.32\textwidth]{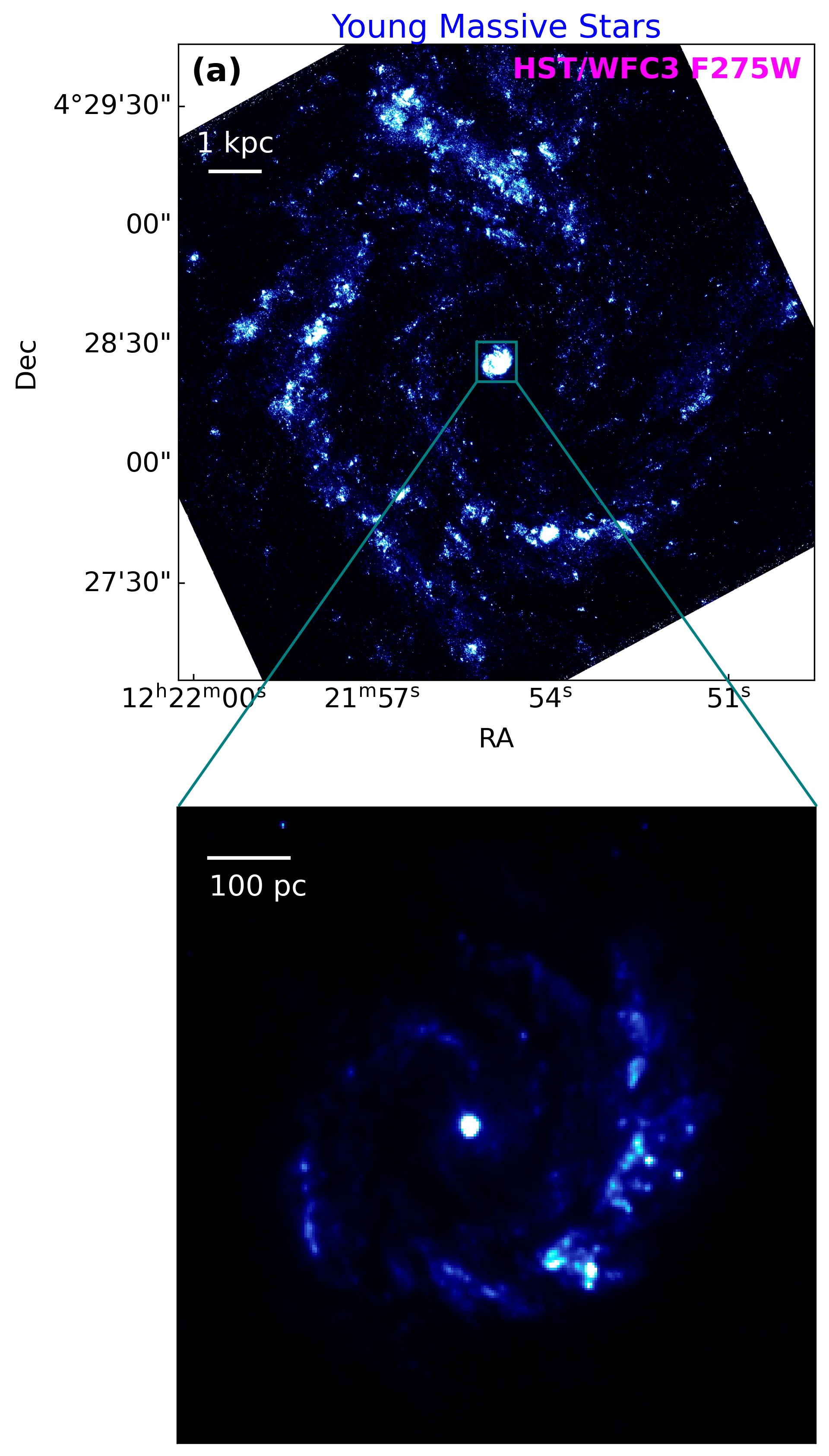}
\includegraphics[width=0.32\textwidth]{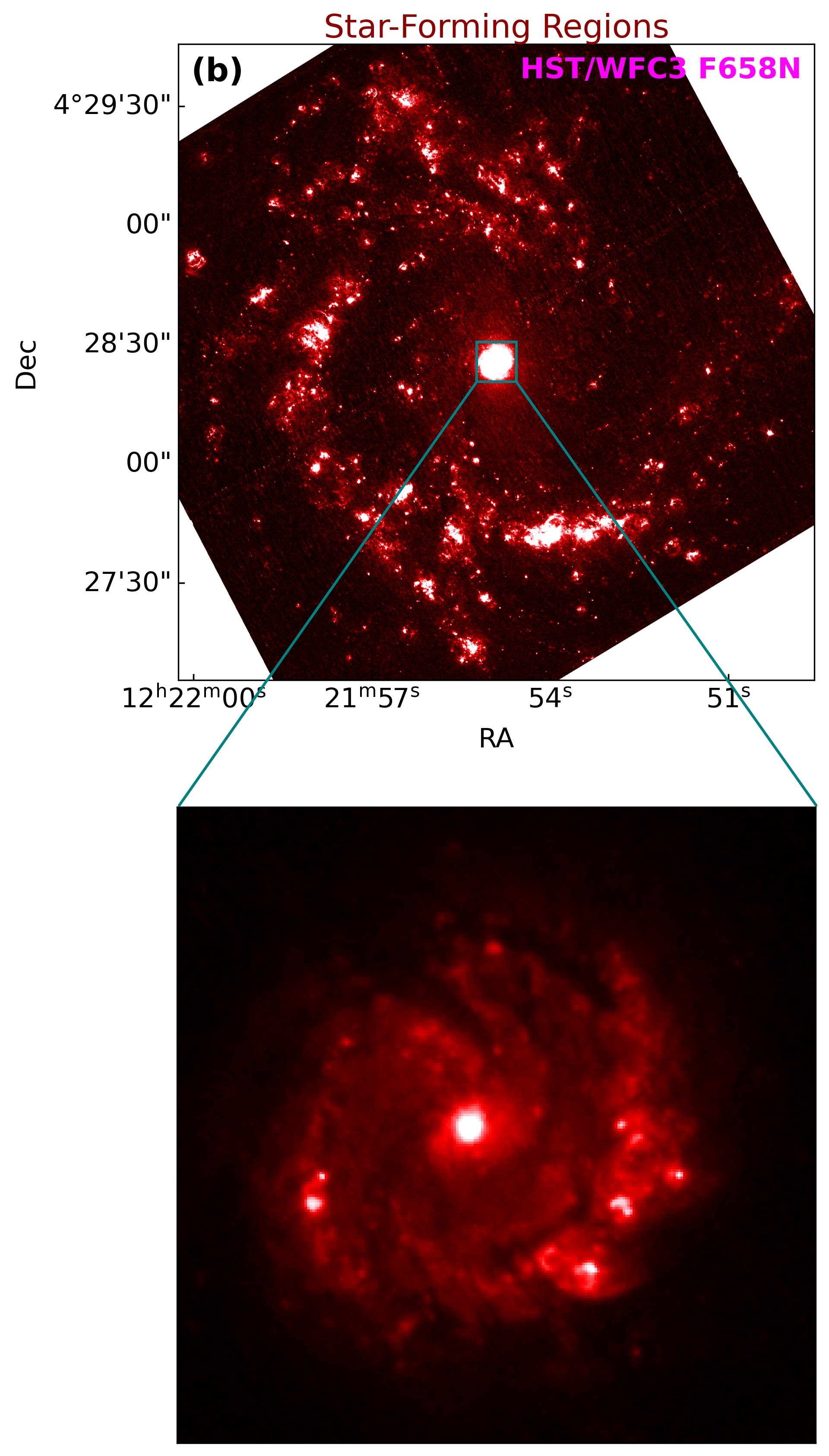}
\includegraphics[width=0.32\textwidth]{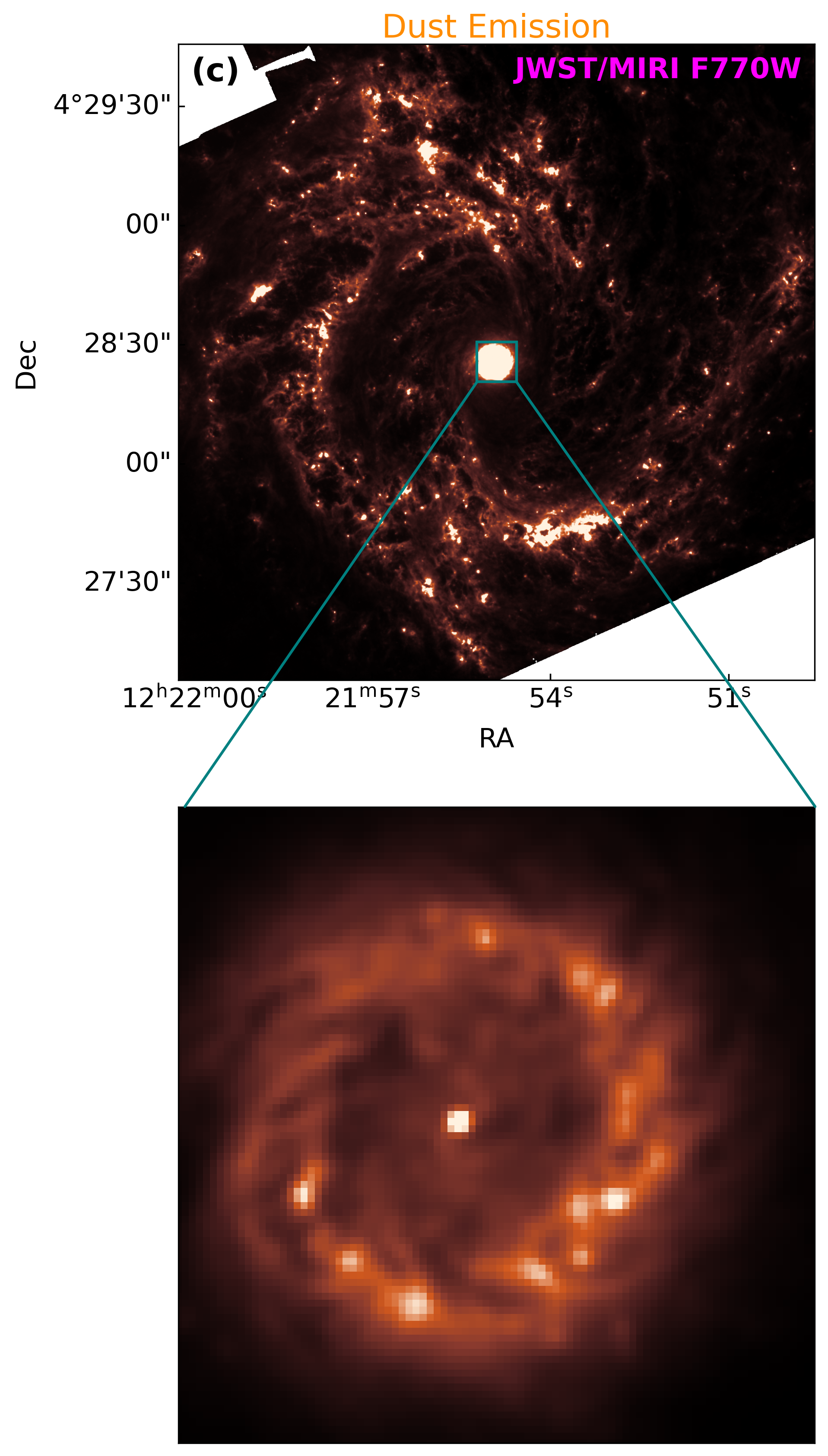}
\caption{
\textbf{Young massive stars, star-forming regions and dust emission from galactic to nuclear scales in NGC\,4303.}
(a) Top, large-scale ultraviolet image of NGC\,4303 obtained with the \textit{Hubble Space Telescope} F275W filter, tracing the emission from young massive stars across the galaxy and revealing a prominent large-scale spiral structure. Bottom, zoom into the central  10$\times$10 arcsec$^2$ region, showing a nuclear spiral structure that extends inward toward the nucleus, where it terminates in a bright central source in which a super star cluster and an active galactic nucleus coexist. 
(b) Top, large-scale \textit{Hubble Space Telescope} F658W image showing ionized-gas emission powered by hot stars in star-forming regions. Bottom, enlarged view of the central region, shown on the same spatial scale as in panel a. 
(c) Top, large-scale \textit{James Webb Space Telescope} MIRI F770W image emphasizing dust emission associated with star formation, particularly through the 7.7\,$\mu$m PAH feature, which traces the large-scale spiral arms. Bottom, zoom into the nuclear region revealing a compact ring-like structure composed of multiple emission knots surrounding a nuclear source.}

\label{fig:overview}
\end{figure*}

On kiloparsec scales, NGC~4303 exhibits well-defined spiral arms (Fig.~\ref{fig:overview}) that converge into a ring-like structure of circumnuclear star-forming regions (CNSFRs) with a radius of $\sim$200--250~pc, composed of filamentary structures that may result from gas fragmentation driven by gravitational instabilities in the disc \cite{Colina00}. This ring is prominently detected in dust emission (Fig.~\ref{fig:overview}), ionized-gas emission, and hot molecular-gas tracers \cite{Rogemar_N4303}. In contrast, ultraviolet observations tracing young massive stars reveal spiral structures extending inward to scales of only a few parsecs from the nucleus \cite{Colina00,Jimenez03}, suggesting that these features may act as channels feeding the central AGN. NGC~4303 is also rich in cold molecular gas \cite{Schinnerer02}, providing a substantial reservoir for both star formation and nuclear activity. Furthermore, the galaxy hosts a bipolar ionized-gas outflow located interior to the circumnuclear ring \cite{Colina99}. The coexistence of ongoing star formation, abundant molecular gas, AGN activity, and a nuclear outflow makes NGC~4303 a unique laboratory for investigating the interplay between nuclear activity and star formation in galaxy centers.

\begin{figure}[t]
\centering
\includegraphics[width=0.4\textwidth]{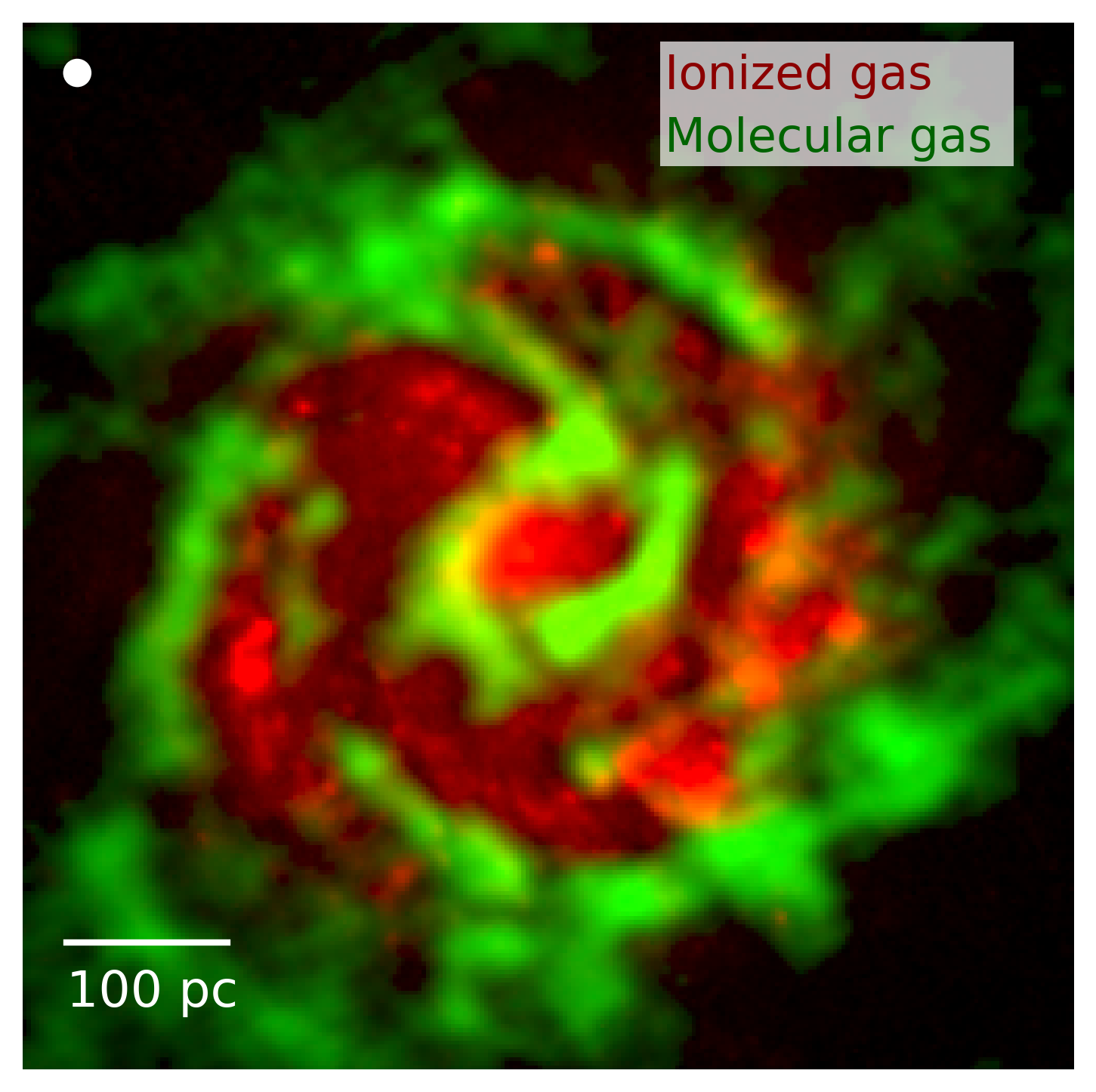}
\caption{
\textbf{Cold molecular gas and star formation in the nuclear region of NGC\,4303.}
RGB image of the central region of NGC\,4303 showing in green the distribution of cold molecular gas traced by the ALMA CO(2--1) emission and in red the ionized-gas emission associated with star-forming regions traced by the HST F658N filter.  The CO(2--1) image is shown in the left panel of Fig.~\ref{fig:ALMA}, while the HST image used here is shown in the bottom-central panel of Fig.~\ref{fig:overview}. The HST image was convolved to match the spatial resolution of the ALMA data (represented by the with filled circle in the top-left corner of the image) before constructing the RGB image. A nuclear CO ring is clearly observed, while the ionized-gas emission appears to fill regions with lower molecular-gas emission, revealing a spatial offset between the cold gas reservoir and the sites of recent star formation.}
\label{fig:inner}
\end{figure}

We now focus on the central $10\times10~\mathrm{arcsec}^{2}$ of NGC~4303, where the physical processes associated with star formation and AGN activity coexist.  The distribution of cold molecular gas, traced by CO emission, differs markedly from that of the ionized gas (Fig.~\ref{fig:inner}), with molecular gas preferentially occupying regions devoid of ionized-gas emission. This spatial segregation may reflect depletion or heating of the cold molecular reservoir in the nucleus and circumnuclear star-forming regions, although secular dynamical processes associated with bars, spiral structures, and circumnuclear rings may also contribute to shaping the observed gas distribution. Indeed, Ref.~ \cite{garcia-burillo24} studied a sample of 45 AGN and 19 non-AGN host galaxies and found that the nuclear molecular-gas concentration decreases markedly in higher-luminosity AGN, with flat or inverted radial profiles, which they interpret as an imprint of AGN feedback on nuclear scales. Thus, although secular processes can also contribute to the central molecular-gas deficit, AGN feedback is likely the primary mechanism responsible for the observed molecular-gas depletion or redistribution in NGC~4303. A prominent feature of the molecular-gas distribution is an inner ring with an outer radius of $\sim$75~pc, located between the nucleus and the CNSFRs. The cold molecular gas motions are largely consistent with disc rotation, although enhanced turbulence is observed in the southern portion of the inner ring. In contrast, hot molecular gas traced by near-infrared H$_2$ rovibrational emission is detected both in the nucleus and along the ring of CNSFRs. Its velocity field is likewise dominated by rotation and exhibits a similar increase in velocity dispersion to the south (see Methods). This indicates that both the cold and hot molecular gas phases are being affected by the ionized-gas outflow.

\begin{figure*}[t]
\centering
\includegraphics[width=0.99\textwidth]{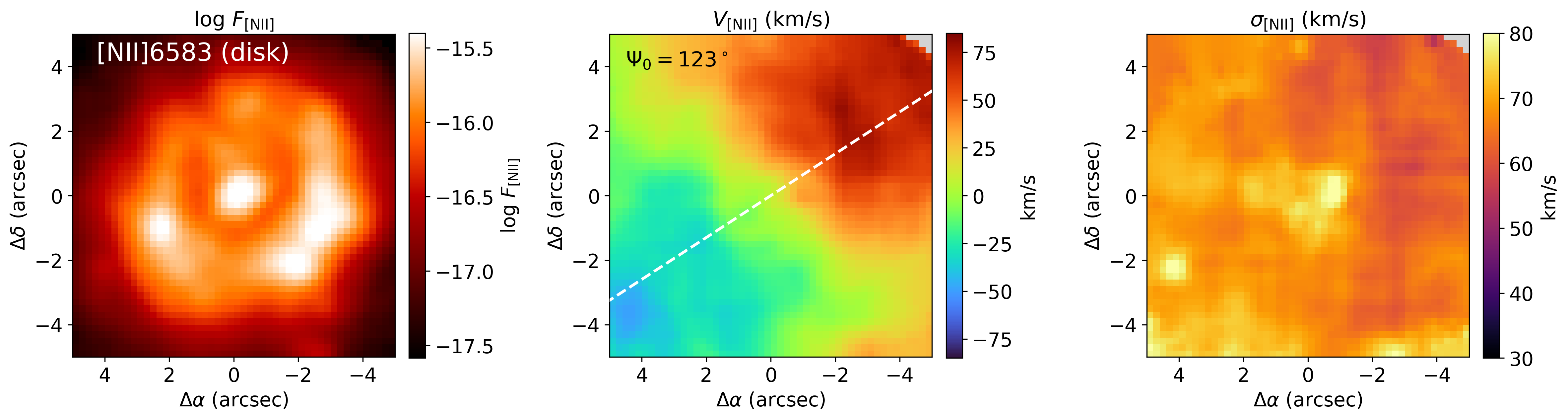}
\includegraphics[width=0.99\textwidth]{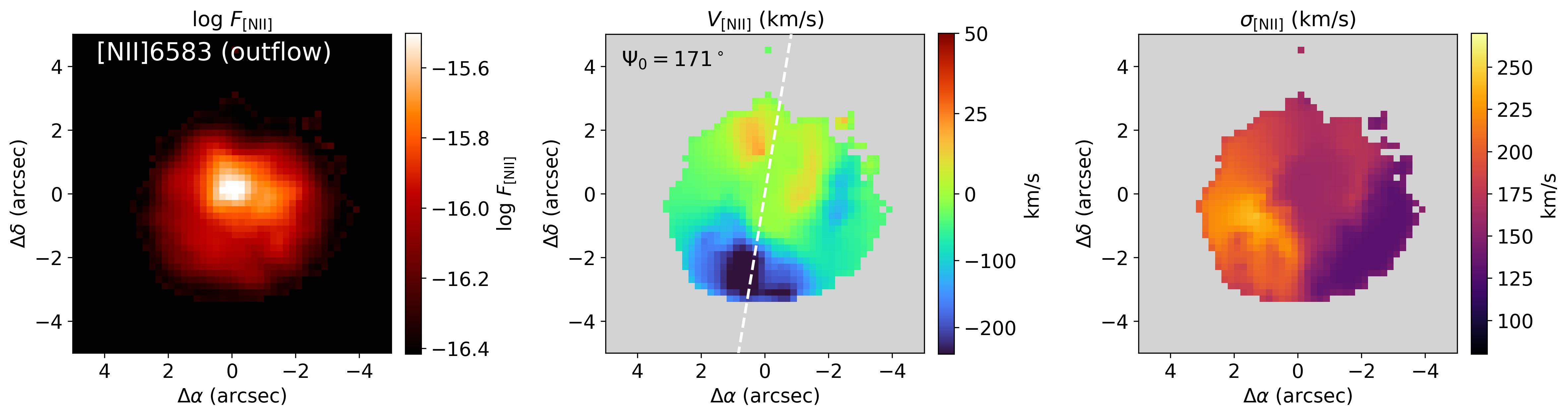}
\caption{\textbf{Ionized-gas distribution and kinematics in the nuclear region of NGC\,4303.}
The figure shows the ionized-gas distribution and kinematics for the disc and outflow components in the inner region of NGC\,4303, traced by the [N\,{\sc ii}]$\lambda$6584 emission line. The upper panels present the results for the disc component traced by the narrow Gaussian component, while the lower panels show the properties of the outflow traced by the broad component. From left to right, the panels display maps of flux, velocity, and velocity dispersion. The disc component reveals the emission from the nuclear star cluster together with the circumnuclear star-forming ring. Its velocity field is dominated by disc rotation, while the velocity-dispersion map shows low values along the ring region. In contrast, the outflow component is mainly confined to the inner region of the ring, presenting blueshifted velocities of up to $\sim250$ km\,s$^{-1}$ south of the nucleus and redshifted velocities of up to $\sim50$ km\,s$^{-1}$ north of the nucleus, together with velocity dispersions reaching $\sim250$ km\,s$^{-1}$.  The dashed lines indicate the kinematic position angles, $\Psi_0$, derived using the {\sc PaFit} routine \cite{Krajnovic2006}.}
\label{fig:NII}
\end{figure*}

 VLT/MUSE observations (see Methods) reveal that the ionized-gas emission lines require two kinematic components to reproduce their profiles: a narrow component associated with gas rotating in the galactic disc and a broad component tracing the outflowing gas (Fig.~\ref{fig:NII}). The narrow component reveals the CNSFRs ring and exhibits kinematics consistent with rotation in the disc plane \citep{Rogemar_N4303}. Its emission is predominantly consistent with photoionization by young massive stars, although the combined BPT and EW(H$\alpha$) diagnostics suggest a possible minor contribution from AGN ionization in some regions (see Methods). In contrast, the broad component is consistent with a bipolar outflow oriented approximately perpendicular to the disc and predominantly confined to the region enclosed by the CNSFRs. Its systematically harder excitation and AGN-like line ratios indicate that the outflowing gas is photoionized by the AGN radiation field (see Methods), supporting an AGN-related origin for the outflow. While these diagnostics do not by themselves distinguish between radiation pressure, AGN winds, or other mechanical launching mechanisms, the spatial association with the AGN and the observed outflow geometry are consistent with a scenario in which radiation pressure may contribute to driving the outflow.

\begin{figure*}[t]
\centering
\includegraphics[width=0.35\textwidth]{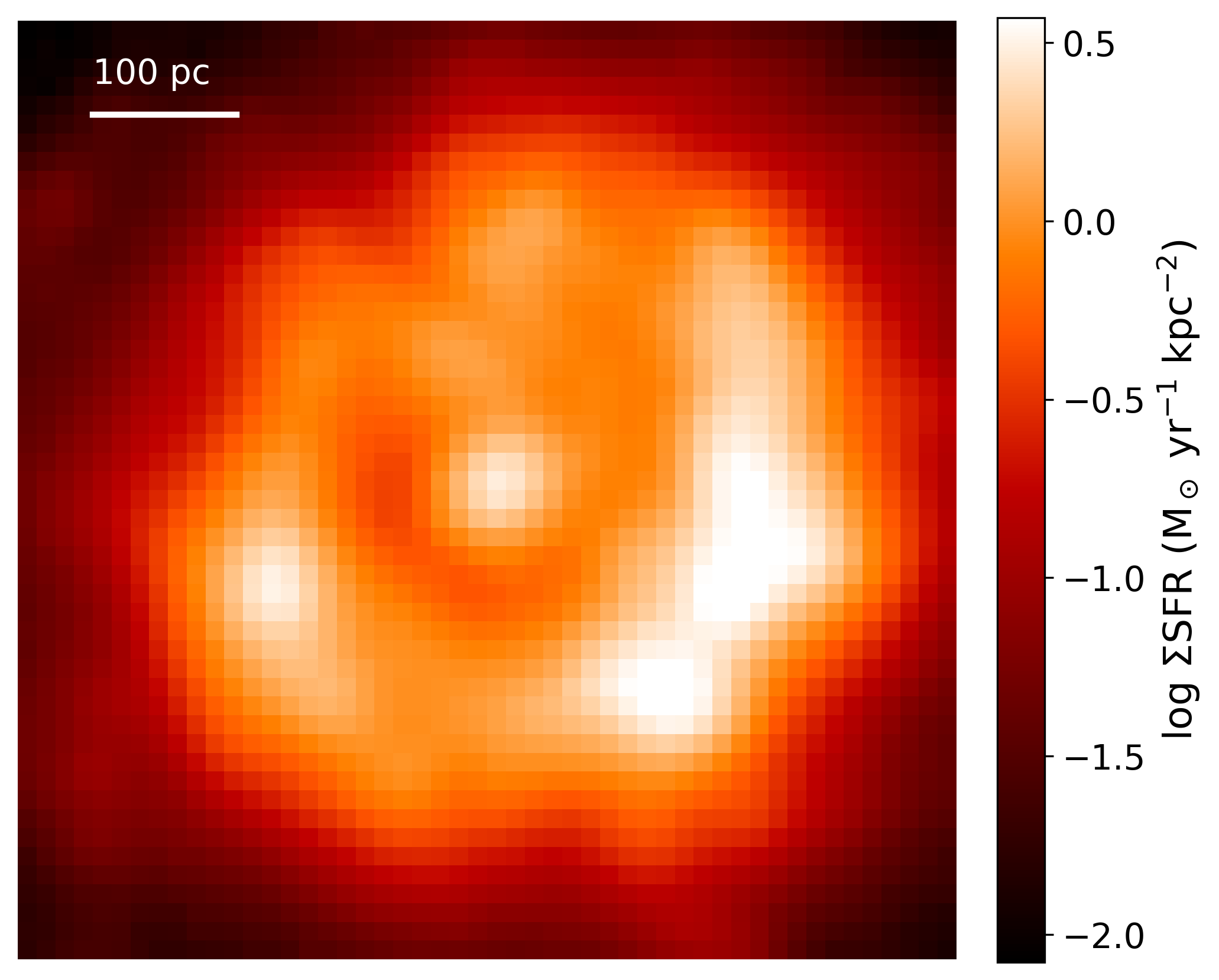}
\hspace{0.1 cm}
\includegraphics[width=0.275\textwidth]{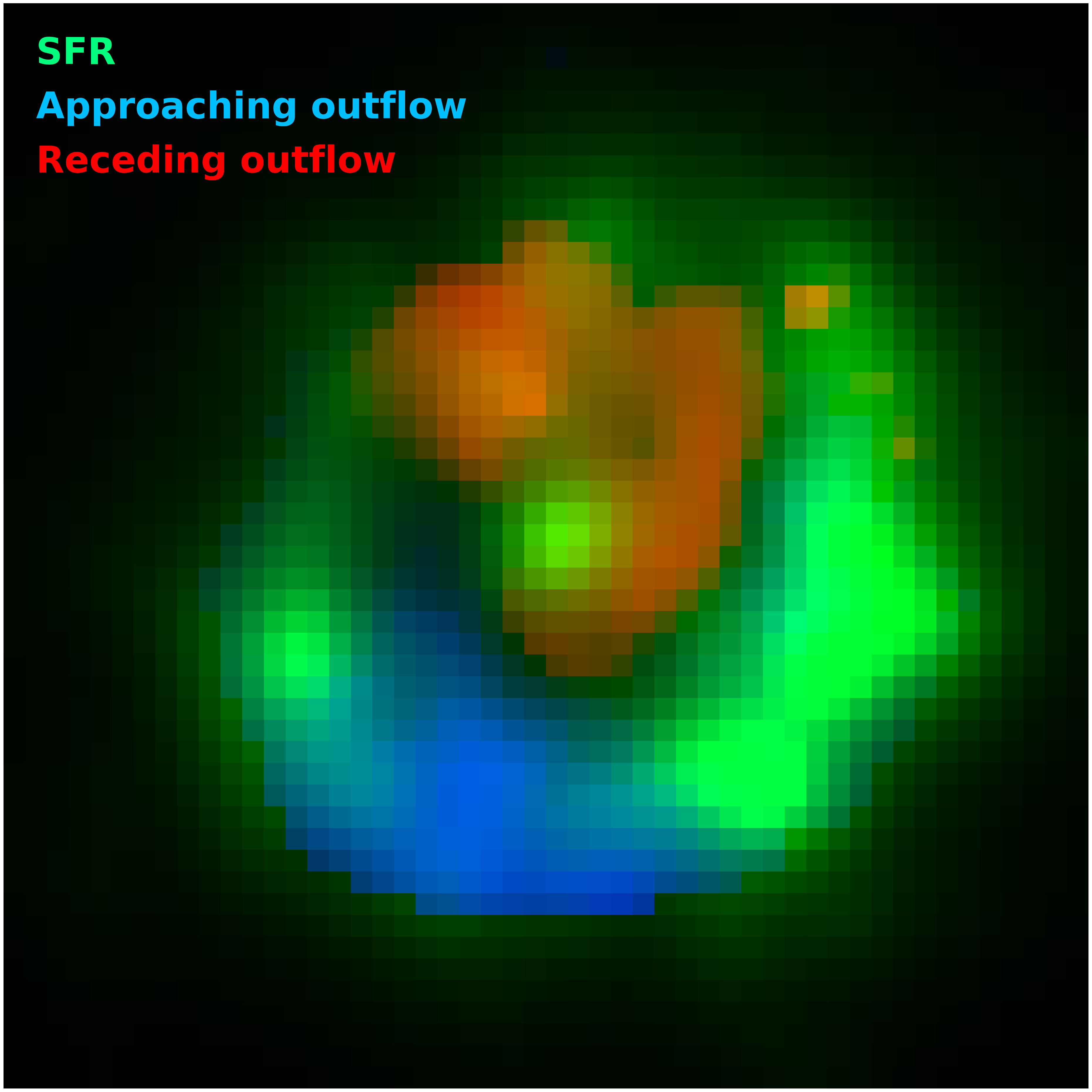}
\includegraphics[width=0.345\textwidth]{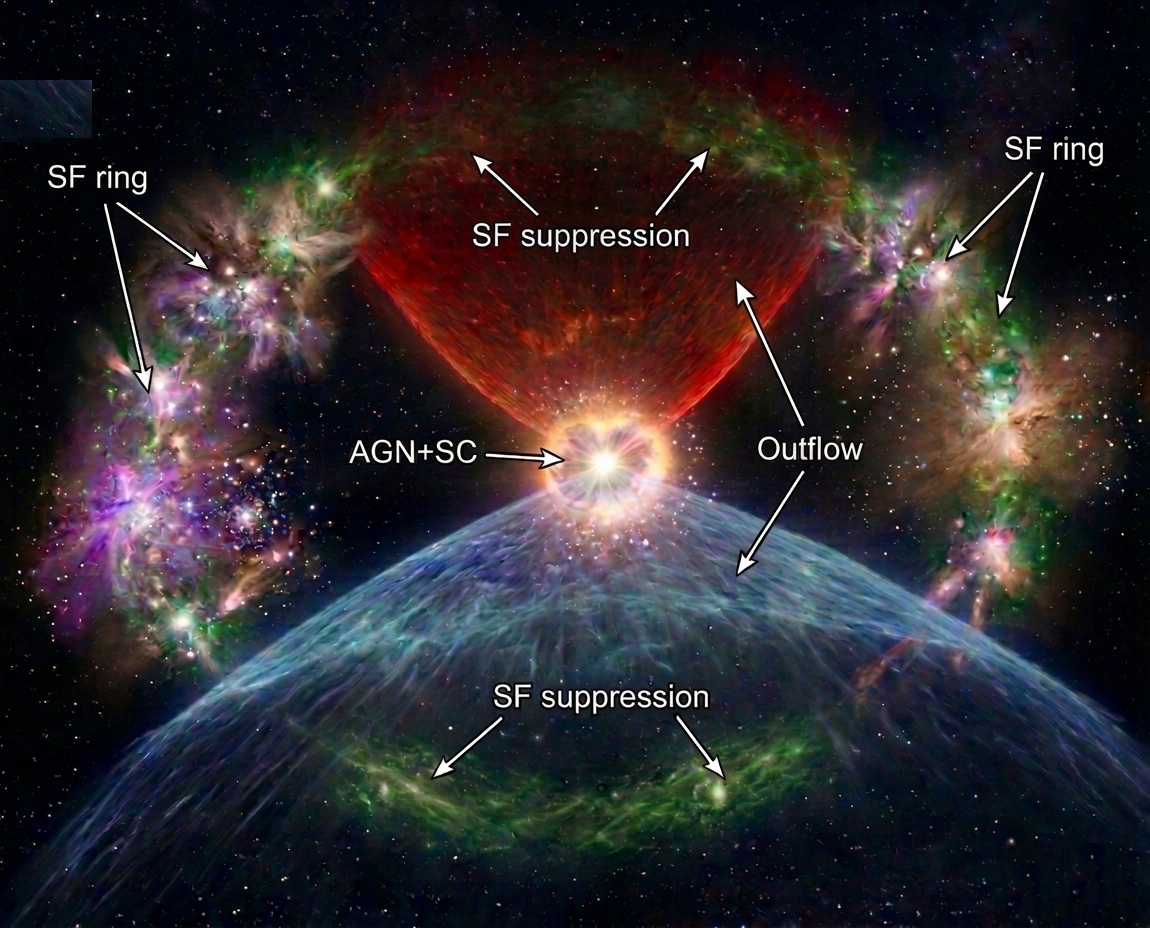}
\caption{
\textbf{Star formation rate distributions and outflows quenching star formation in the central region of NGC 4303}. Left: SFR surface density map derived from \textit{VLT}/MUSE H$\alpha$ emission, clearly delineating the nuclear star-forming ring. Enhanced star formation activity is observed predominantly on the western side of the nucleus and also toward the eastern side, while lower star formation rates are found approximately along the north--south direction. Center: RGB composite image showing the SFR (green channel) together with the ionised gas outflow. Blueshifted emission (blue channel) traces the approaching outflow cone, while redshifted emission (red channel) traces the receding cone. The near-side wall of the redshifted cone intersects the disc plane to the north, whereas the far-side wall of the blueshifted cone intersects the disc to the south. In both regions of intersection, star formation appears suppressed, consistent with negative feedback associated with outflow–disc interaction.
 Right: Schematic representation of the central $10\times10~\mathrm{arcsec}^{2}$ region of NGC\,4303, ilustrating the composite SF+AGN nucleus, the circumnuclear star-forming ring, and the AGN-driven ionized gas outflow. In the regions where the outflow intersects the star-forming ring, the star-forming emission becomes significantly weaker and partially quenched.}
\label{fig:schema}
\end{figure*}

 By separating the disc and outflow components of the ionized gas, we derive a spatially resolved map of the star formation rate (SFR) density (Fig.~\ref{fig:schema}). The SFR is estimated from the narrow H$\alpha$ component flux, which is dominated by star formation, while the broad component is associated with AGN ionization. The narrow and broad components are reliably separated based on their distinct line widths and ionization properties, making contamination of the SFR estimate by the broad outflow component unlikely. We also independently estimated the SFR density from the narrow Br$\gamma$ emission using the \textit{VLT/SINFONI} data, obtaining values consistent with those derived from H$\alpha$, providing an additional check of the SFR estimates. The nuclear star cluster and the circumnuclear star-forming ring have SFRs of $(2.2\pm0.1)\times10^{-2}$ and $(2.7\pm0.07)\times10^{-1}$\,M$_\odot$\,yr$^{-1}$, respectively (see Methods), with the integrated SFR of the ring consistent with values reported for nuclear rings in nearby galaxies  \cite{Dors08,Falcon-Barroso14,Hennig18}.
 Remarkably, the CNSFRs intersected by the projected bipolar outflow exhibit systematically lower SFR densities than those located outside the outflow region. This spatial anticorrelation indicates that the AGN-driven outflow is suppressing star formation where it interacts with the interstellar medium (Fig.~\ref{fig:schema}).  We find that the mean SFR within the outflow region is only 55--60\% of that measured outside the outflow, corresponding to a suppression of $(2.6$--$5.7)\times10^{-2}\,{\rm M_\odot\,yr^{-1}}$ in the SFR of the circumnuclear ring.  

 An illustration of the proposed physical scenario for NGC~4303 is shown in the right panel of Fig.~\ref{fig:schema}, illustrating the interaction between the AGN-driven bipolar outflow and the circumnuclear star-forming ring, and the resulting localized suppression of star formation. We interpret the observed emission as arising predominantly from the front wall of a hollow bicone. In this scenario, the southern side exhibits higher line-of-sight velocities, whereas the velocities on the northern side are closer to zero. This difference can be naturally explained by the geometry of the outflow: the northern wall intersects the plane of the galactic disc and is therefore oriented more nearly perpendicular to our line of sight than the southern wall, resulting in a smaller projected velocity along the line of sight.
 Previous studies of low-luminosity AGN have reported depleted molecular-gas reservoirs and reduced star formation in regions dominated by AGN ionization, providing indirect evidence for AGN-driven quenching \cite{George19,garcia-burillo24}. At cosmic noon, cavities in narrow H$\alpha$ emission co-spatial with powerful ionized outflows have been interpreted as evidence for outflow-induced suppression of star formation \cite{Cano-diaz12,Cresci15}. However, this interpretation was challenged by ALMA observations revealing dust-obscured star formation within the reported cavities \cite{Scholtz21}. Furthermore, these observations were obtained at substantially lower spatial resolution than studies of nearby galaxies. By resolving the impact of the outflow on circumnuclear star-forming regions, our measurements provide direct evidence that outflows driven by low-luminosity AGN can actively suppress star formation in their host galaxies.

\section{Discussion}

\begin{figure*}[t]
\centering
\includegraphics[width=0.99\textwidth]{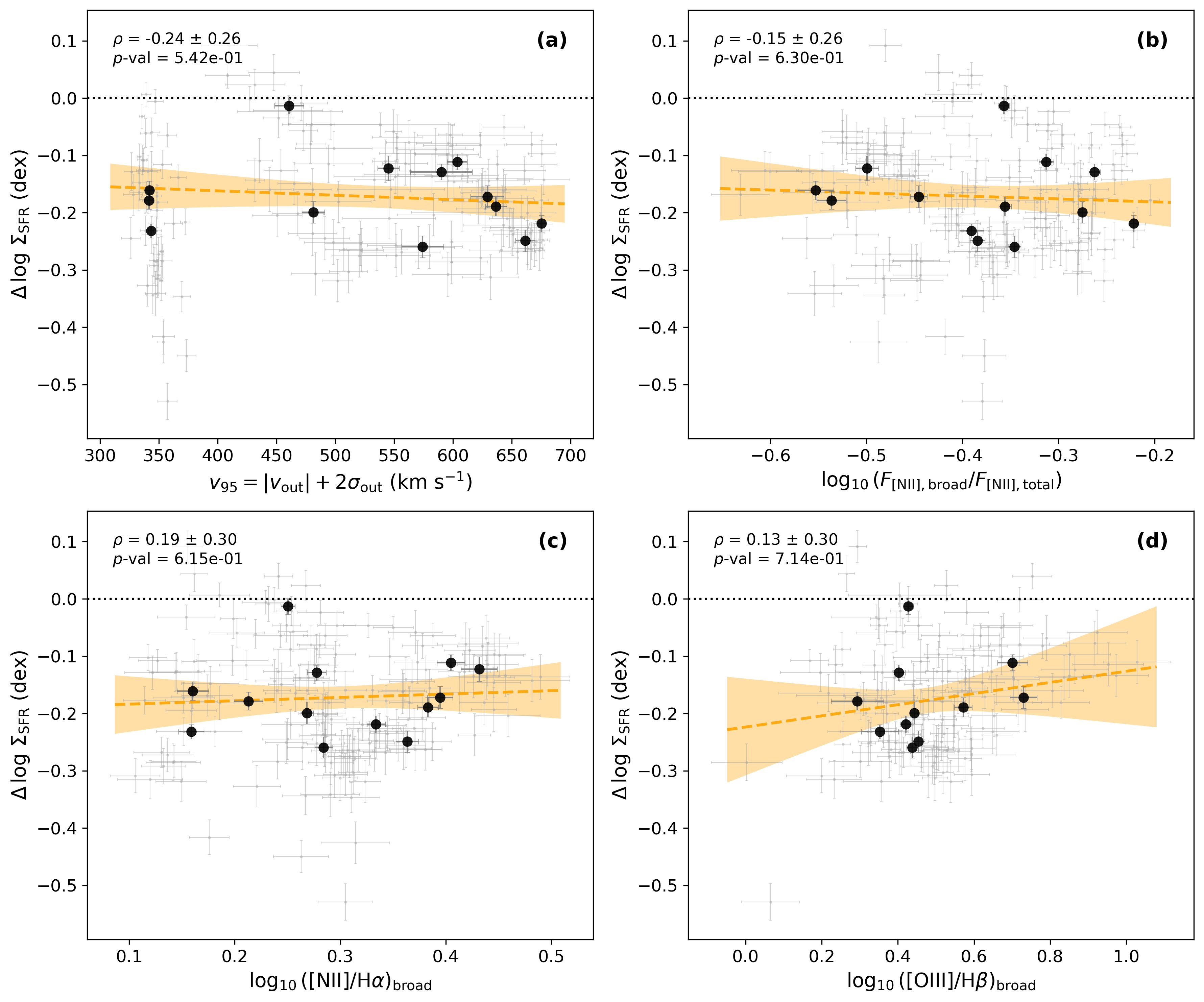}
\caption{\textbf{Comparison between the SFR deficit and different outflow and excitation diagnostics within the circumnuclear ring.} 
The panels show the SFR deficit, $\Delta\log\Sigma_{\rm SFR}$, as a function of the outflow velocity, $v_{95}=|v_{\rm out}|+2\sigma_{\rm out}$ (a), the outflow strength,  $\log(F_{\rm [N\,II],broad}/F_{\rm [N\,II],total})$ (b), and the gas excitation indicators,  $\log([\mathrm{N\,II}]/\mathrm{H}\alpha)$ (c) and $\log([\mathrm{O\,III}]/\mathrm{H}\beta)$ (d).  
Gray points represent individual MUSE spaxels, while black points correspond to independent resolution  elements sampled with 0.3 arcsec radius apertures. The dashed lines show linear fits to the aperture 
measurements, with the shaded regions indicating the corresponding $1\sigma$ confidence intervals. The Spearman rank correlation coefficient, its bootstrap uncertainty, and the corresponding bootstrap $p$-value are indicated in each panel. }
\label{fig:scatter}
\end{figure*}

In order to investigate whether the SFR suppression within the projected bicone is related to the strength and kinematics of the outflow or to the ionization state of the gas, we performed a resolution-element-level comparison between the SFR deficit and several outflow and excitation diagnostics (Figure~\ref{fig:scatter}). The SFR deficit was determined within the bicone by comparing the SFR surface density at each position with that measured in regions outside the bicone at the same galactocentric radius (see Methods for details). Although a visual trend between the outflow velocity, $v_{95}$, and the SFR deficit is apparent, this trend is not statistically significant. Moreover, the observed outflow velocity is affected by projection effects, which may introduce additional scatter and prevent a direct assessment of the intrinsic outflow velocity. No statistically significant correlation is found between $\Delta\log\Sigma_{\rm SFR}$ and the broad-component strength or either of the two excitation indicators, $\log([\mathrm{N\,II}]/\mathrm{H}\alpha)$ and $\log([\mathrm{O\,III}]/\mathrm{H}\beta)$. Thus, while the reduced SFR in the bicone sectors is consistent with localized negative AGN feedback, these correlations do not provide sufficient evidence to distinguish between suppression associated with the mechanical interaction of the outflow and effects related to the AGN radiation field.

A rough estimate of the potential impact of the AGN-driven outflow on circumnuclear star formation can be obtained by integrating the estimated SFR deficit over a representative AGN duty-cycle timescale. The deficit is estimated by comparing the observed integrated SFR across the circumnuclear ring with the value expected if the ring had the same mean SFR per spaxel as the region outside the outflow bicone (see Methods). This yields a deficit of $(2.6$--$5.7)\times10^{-2}\,{\rm M_\odot\,yr^{-1}}$. Assuming this suppression is sustained over a typical AGN duty-cycle timescale of $\sim10$ Myr, the cumulative stellar mass deficit would be approximately $5\times10^5\,M_\odot$. This estimate illustrates the potential cumulative impact of the inferred suppression rather than measuring the stellar mass actually prevented from forming during a single AGN episode. 

 The different timescales associated with AGN variability and star formation should be considered when interpreting this result. The H$\alpha$-based SFR traces the formation of massive stars over timescales of a few Myr, whereas AGN activity can vary on substantially shorter timescales  \cite{Kennicutt12,Schawinski15}. Therefore, the observed suppression does not require the AGN to remain continuously active throughout the timescale adopted for the stellar mass deficit estimate. Instead, the spatial correspondence between the outflow and the regions of reduced SFR indicates that the current or recent AGN episode is sufficiently long-lived, or that its impact on the interstellar medium persists long enough, to affect the star formation.

Importantly, cosmological simulations indicate that repeated AGN cycles are required to cumulatively suppress stellar mass growth and reproduce the observed galaxy population  \cite{Beckmann17, Scharre24, Harrison24}. In this context, low-luminosity AGN feedback may act primarily as a maintenance mode, preventing excessive star formation in present-day galaxies. Given the relevant timescales of both star formation and AGN variability, our results suggest that such feedback may be more frequent than observationally inferred, and may often remain undetected simply because it is not captured during the short-lived phases in which it is actively shaping the interstellar medium.

 New observations, such as mid-infrared integral-field spectroscopy, could help assess whether the inferred SFR suppression reflects a genuine reduction in star formation or is partly influenced by highly obscured star-forming regions not traced by optical H$\alpha$ and near-infrared Br$\gamma$ emission. Independent star-formation tracers, such as PAH features and the [Ne II] emission line, together with spatially resolved diagnostics of dust and gas excitation, could provide further insight into the origin of the localized reduction in star formation observed in NGC 4303.


\section{Methods} \label{sec:methods}

We use multiwavelength observations of NGC\,4303, spanning from the ultraviolet to millimeter wavelengths, to investigate the distribution and kinematics of gas across spatial scales ranging from several kiloparsecs down to a few tens of parsecs. 
This broad wavelength coverage allows us to trace the different phases of the interstellar medium, recent and past star-formation activity, and the impact of nuclear activity on the host galaxy. 
 A summary of the key properties of the observational data sets, including the instruments, wavelength or frequency coverage, spatial resolution, and observation dates, is provided in Table~\ref{tab:observations}. When individual datasets are analysed separately, we use their native spatial resolution. For comparisons involving two or more datasets, the higher-resolution data are convolved to match the spatial resolution of the lowest-resolution dataset considered in the comparison. The astrometric registration of the HST, JWST, MUSE, and ALMA data was based on their respective WCS information. The SINFONI data were registered by assuming that the near-infrared continuum peak coincides with the optical continuum peak. Any residual astrometric offsets are expected to be small compared with the spatial resolution of MUSE, the lowest-resolution dataset used in our analysis, and are therefore unlikely to significantly affect the spatial associations discussed in this work.
In the following sections, we describe in detail the observational data sets, data reduction procedures, and analysis methods employed throughout this work.

\begin{table*}
\centering
\caption{\justifying
Summary of the imaging, integral-field spectroscopic, and ALMA spectral-line observations of NGC\,4303 used in this work. The PSF FWHM is given for the imaging and integral-field observations, while the synthesized beam is given for the ALMA data.}
 \label{tab:observations}
\begin{tabular}{|cccccc|}
\hline
\multicolumn{6}{|c|}{\bf Images}\\
\hline
Telescope & Instrument & Filter & PSF & PI & Obs. date  \\
\hline
HST & WFC3/UVIS & F275W  & 0.08$^{\prime\prime}$ & Lee &  2020/03/29  \\
HST & WFC3/UVIS & F658N  & 0.07$^{\prime\prime}$ & Chandar & 2024/03/26  \\
JWST & MIRI & F770W & 0.30$^{\prime\prime}$ & J. Lee &  2023/01/31 \\
\hline
\multicolumn{6}{|c|}{\bf Integral Field Spectroscopy}\\
\hline
Telescope & Instrument & Spec. Range & PSF & PI & Obs. date  \\
\hline
VLT & MUSE & 4650--9300~\AA & 0.6$^{\prime\prime}$ & Schinnerer &   2019/05/10 \\
VLT & SINFONI & 1.97--2.44~$\mu$m & 0.5$^{\prime\prime}$ & Colina & 2009/02/16-18 \\
\hline
\multicolumn{6}{|c|}{\bf Spectral-line Cube}\\
\hline
Telescope & Transition & Spec. Range & Beam & PI & Obs. date  \\
\hline
ALMA &  CO(2--1) &{\scriptsize 215.92--233.97\,GHz} & 0.27$^{\prime\prime}$ & Schinnerer & 2024/05/31 \\
\hline
\end{tabular}
\end{table*}

\subsection{Hubble Space Telescope images}

Images of NGC\,4303 have been obtained multiple times with the \textit{Hubble Space Telescope} (\textit{HST}), using different instruments, filters, and observational configurations. In this work, we make use of two recent datasets obtained with the Wide Field Camera 3 (WFC3/UVIS) through the F275W and F658N filters, which together probe both recent star formation and ionized gas in the nuclear and circumnuclear regions of the galaxy. The F275W band traces ultraviolet continuum emission from young, massive stars, while the narrow-band F658N filter isolates nebular emission associated with the H$\alpha$ and [N\,{\sc ii}] lines (Fig.~\ref{fig:overview}).

 The observations were carried out on 2020 March 29 (F275W; GO-15654, PI: J. Lee) and 2024 March 26 (F658N; GO-17126, PI: R. Chandar), as part of the  Physics at High Angular resolution in Nearby GalaxieS (PHANGS)-HST survey \cite{Lee22,Chandar25}. In this work, the HST images provide a high-resolution view of the spatial distribution of young stellar populations and star-forming regions, complementing the spectroscopic and molecular-gas data used to characterize the nuclear environment of NGC\,4303. The total exposure times are 2190\,s and 2336\,s, respectively, obtained from six and eight individual exposures. We use data retrieved directly from the Mikulski Archive for Space Telescopes (MAST), which were processed using the standard \texttt{AstroDrizzle} pipeline within \texttt{DrizzlePac} (v3.10.0 for the F658N dataset), producing final combined images with a uniform pixel scale of $0.0396$ arcsec/pixel. The F658N reduction additionally employed a dithering pattern (\texttt{WFC3-UVIS-GAP-LINE}) to improve spatial sampling and to cover the detector chip gap.

\subsection{James Webb Space Telescope images}

We use observations of NGC\,4303 obtained with the \textit{James Webb Space Telescope} (\textit{JWST}), which are part of the PHANGS-JWST survey  \cite{Lee23}. In particular, we analyse Mid-Infrared Instrument (MIRI) imaging in the F770W filter, which traces emission from warm dust and PAHs, providing a complementary view of the spatial distribution of obscured star-forming regions and the interstellar medium (Fig.~\ref{fig:overview}).

The data were acquired on 2023 January 31 as part of program GO-2107 (PI: J. Lee), using the MIRI instrument in full-frame imaging mode. The observations consist of a 4-point dither pattern comprising 16 individual exposures, with a total effective exposure time of 355.2\,s obtained using the FASTR1 readout mode. The data were processed with the standard \textit{JWST} pipeline (v1.20.2) and retrieved from the MAST. The final reduced image includes standard processing steps such as background matching, outlier rejection, and astrometric alignment via the \texttt{TWEAKREG} procedure. 

\subsection{VLT MUSE observations}
\subsubsection{The data}
We analyse observations of NGC\,4303 obtained with the Multi Unit Spectroscopic Explorer (MUSE) on the Very Large Telescope (VLT), from the PHANGS-MUSE survey \cite{Emsellem22}. MUSE is an optical integral-field spectrograph covering the wavelength range from approximately 465 to 930\,nm, with a spectral resolution of $R \sim 3000$ and a sampling of 1.25\,\AA\ per spectral pixel \cite{bacon10}. The observations of NGC\,4303 were carried out in the Wide Field Mode, which provides a field of view of about $1 \times 1$\,arcmin$^{2}$ and a spatial sampling of 0.2\,arcsec. They were obtained under program 1100.B-0651 (PI: E. Schinnerer), with a total integration time of 23\,220\,s distributed over nine observing blocks.  The MUSE data of NGC\,4303 have been used in several PHANGS-MUSE studies, including investigations of the H\,II-region population and luminosity function  \citep{Santoro22}, the origin of diffuse ionized gas  \citep{Belfiore22}, the stellar population properties  \citep{Belfiore23,Pessa23}, and the properties and excitation classification of individual ionized nebulae  \citep{Congiu23,Groves23}, among others.  However, these studies primarily considered NGC\,4303 as part of the larger PHANGS-MUSE galaxy sample, and no dedicated spatially resolved analysis of the ionized-gas emission structure and kinematics of NGC\,4303, including the decomposition into distinct kinematic components, has been presented to date. Here, we use these data to characterize the spatial distribution, excitation, and kinematics of the ionized gas and to identify the outflow component in the central region of the galaxy.

The data were reduced using the standard MUSE pipeline \citep{weilbacher20}, including bias subtraction, flat-fielding, wavelength calibration, geometric and astrometric corrections, atmospheric refraction correction, flux calibration, and sky subtraction. The final science-ready data cube was retrieved from the ESO Science Portal and follows this standard reduction procedure. This dataset provides simultaneous spatial and spectral information, enabling a detailed investigation of the distribution and kinematics of both the ionized gas and the stellar component in the nuclear region of the galaxy.

\subsubsection{Stellar populations}\label{sec:SPs}

We use the penalized Pixel-Fitting method ({\sc ppxf}) \cite{cappellari04,Cappellari17} to model the underlying stellar population in the spectra. This approach allows us to characterize the spatially resolved star formation history and to separate the stellar continuum from the observed spectra. By subtracting the best-fitting stellar component, we construct a gas-pure data cube, which is then used to analyse the emission lines and the kinematics of the ionized gas. The {\sc ppxf} code requires a set of spectral templates to reproduce the observed galaxy spectra. We constructed the spectral base using the FSPS stellar population models \cite{Conroy+09,Conroy+10}, adopting a Salpeter initial mass function \cite{Salpeter+55}.  The library consists of simple stellar population (SSP) templates, each representing a coeval stellar population with a single age and metallicity. It includes 16 stellar ages ($t=$0.001, 0.002, 0.003, 0.004, 0.005, 0.0075, 0.01, 0.02, 0.05, 0.1, 0.5, 1.0, 2.0, 5.0, 10.0, and 13.0\,Gyr) and three metallicities ($Z=$ 0.5, 1.0, and 2.0\,$Z_\odot$). The FSPS models are well suited for this work because they include a detailed description of young stellar populations, which is important for modelling the recent star formation present in the circumnuclear ring of NGC\,4303.  f We did not include an additional power-law component in the spectral base to account for a possible AGN featureless continuum (FC). This choice is supported by previous analyses of NGC\,4303, which found no evidence for a significant non-stellar continuum contribution in the near-infrared spectrum  \citep{Dametto19}. Moreover, a featureless AGN continuum can be strongly degenerate with young stellar populations, and the FC fraction derived from spectral synthesis should therefore be regarded as an upper limit to the contribution of a genuine non-stellar continuum  \citep{Cid04}. Given the lack of independent evidence for a significant FC in NGC\,4303, we restrict the spectral base to stellar templates. The stellar extinction was fitted as a free parameter in {\sc ppxf}, independently of the nebular extinction derived from the emission lines. No regularization was applied to the template weights. The light fractions were calculated at a reference wavelength of 5100~\AA\ in the rest frame. Although the template library includes three metallicities, a detailed analysis of the stellar-population properties, including the effects of age--metallicity degeneracy  \cite{Worthey94} and possible stellar-metallicity gradients, is beyond the scope of this work.

\begin{figure*}[h]
\centering
\includegraphics[width=0.99\textwidth]{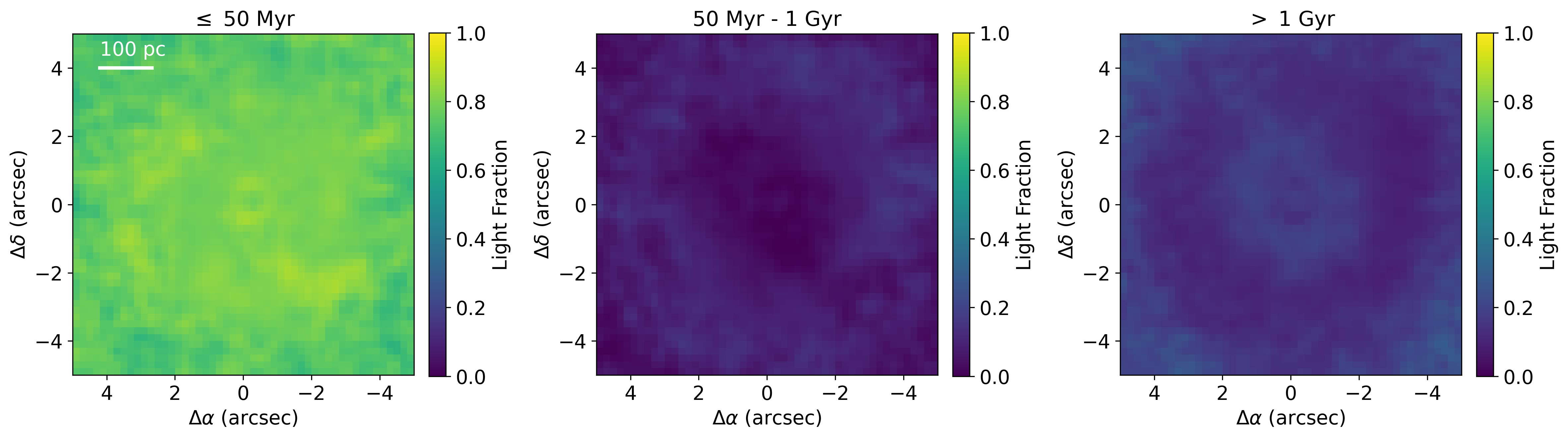}
\caption{\textbf{Spatial distribution of stellar populations in the nuclear region of NGC\,4303.}
From left to right, the panels show the light-fraction contribution of young ($t \leq 50$ Myr), intermediate-age ($50$ Myr $< t \leq 2$ Gyr), and old ($t > 2$ Gyr) stellar populations derived using the \texttt{pPXF} spectral synthesis code applied to the \textit{MUSE} data cube of NGC\,4303. The light fractions are evaluated at 5100\,\AA\ in the rest frame.  The maps reveal that the young stellar population dominates the emission in the central region of the galaxy, reaching contributions close to 100\% along the circumnuclear star-forming ring. A smaller contribution from intermediate-age stellar populations is also observed in the ring region, indicating previous episodes of star formation. In contrast, the old stellar population reaches its highest contributions outside the ring. The light fraction associated with the young stellar population shows a slight decrease to the north and south of the nucleus, in regions spatially coincident with the outflow, suggesting quenching of star formation driven by the nuclear outflow.}
\label{fig:SPs}
\end{figure*}

 Figure~\ref{fig:SPs} shows the spatial distribution of the stellar populations in three broad age bins. Given the strong degeneracies between SSPs of similar ages, the individual population weights should not be interpreted as a detailed reconstruction of the star-formation history. Measurement uncertainties and the limited number of independent spectral constraints can redistribute the contribution of a given population among SSPs with similar ages. We therefore group the stellar populations into broad age intervals to provide a more robust characterization of the relative contributions of young, intermediate-age, and old populations, as proposed by Ref.  \cite{Cid01}: young ($t \leq 50$ Myr), intermediate-age ($50$ Myr $< t \leq 2$ Gyr), and old ($t > 2$ Gyr).

The stellar population synthesis results show that the flux contribution is strongly dominated by young stellar populations, reaching values close to 100\% within the star-forming ring.  In addition, the ring also presents a non-negligible contribution ($\sim$10\%) from intermediate-age stellar populations, suggesting the occurrence of previous episodes of star formation. Outside the ring and the nucleus, the contribution from old stellar populations becomes progressively more significant, as expected for the underlying bulge component dominated by evolved stars (Fig.~\ref{fig:SPs}). Similar results are found in near-infrared measurements \cite{Dametto19}, revealing multiple episodes of star formation associated with the circumnuclear ring and younger stellar populations concentrated within $\sim$250\,pc from the nucleus.

\subsubsection{Emission-line fitting}

\begin{figure*}[h]
\centering
\includegraphics[width=0.99\textwidth]{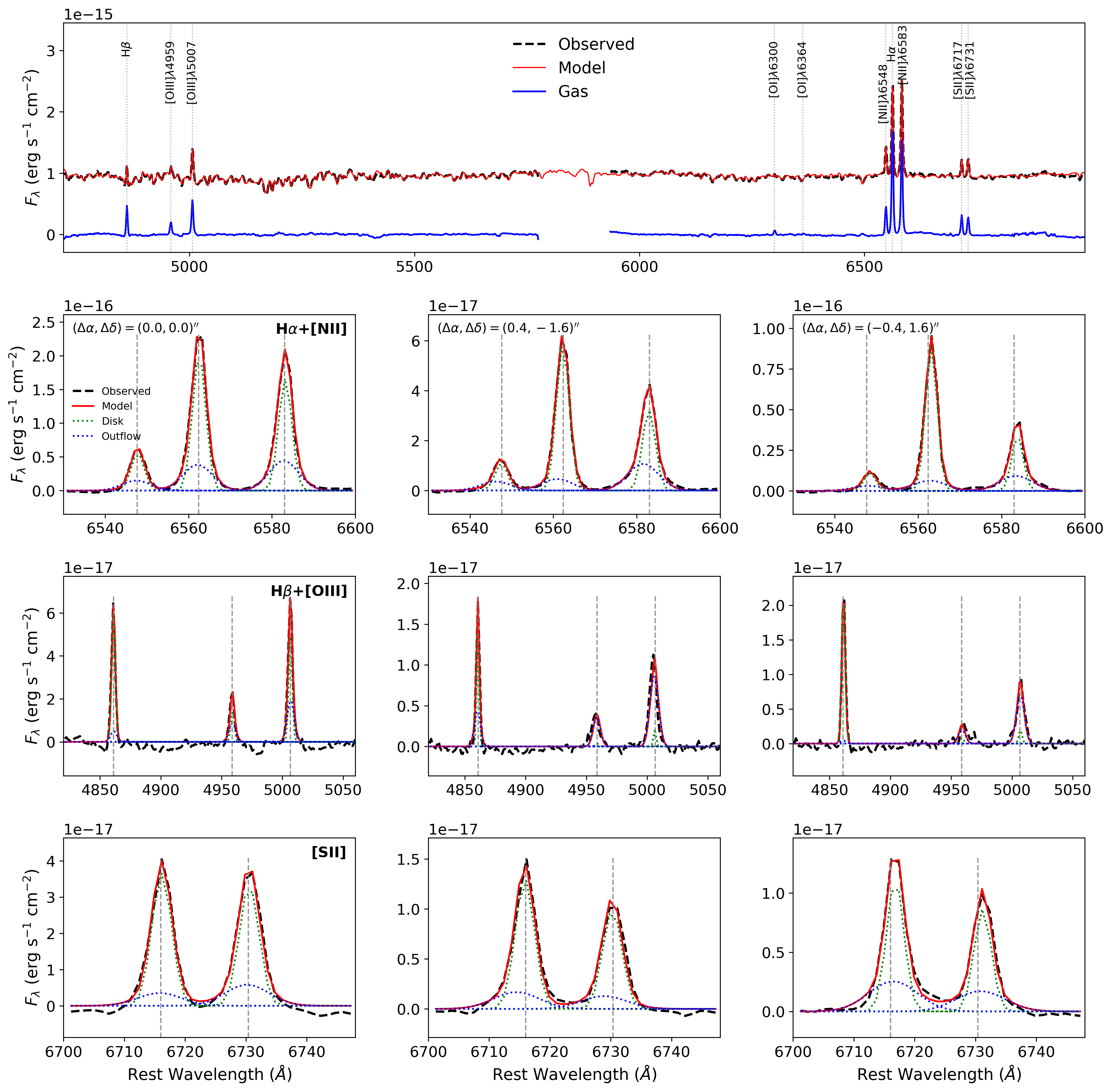}
\caption{ Nuclear spectrum of NGC~4303 integrated within a $0.3^{\prime\prime}$-radius aperture (top), showing the observed spectrum (black dashed), the best-fitting model (red), and the stellar-subtracted gas spectrum (blue). The main emission lines are indicated by their labels. The lower panels show the observed and modeled emission-line profiles for the nucleus, blueshifted outflow, and redshifted outflow components, respectively, with their spatial positions indicated in each panel. The second row displays the H$\alpha$+[N\,II]\,$\lambda\lambda$6548,6584 complex, the third row shows the H$\beta$+[O\,III]\,$\lambda\lambda$4959,5007 complex, and the fourth row presents the [S\,II]\,$\lambda\lambda$6717,6731 doublet. The green and blue curves represent the disc and outflow Gaussian components, respectively, while the vertical gray dashed lines indicate the expected line positions at the systemic velocity.
}
\label{fig:fits_examples}
\end{figure*}

To measure the emission-line fluxes and gas kinematics, we used the {\sc ifscube} Python package \cite{Ruschel-Dutra21} to fit the emission-line profiles of H$\beta$, [O\,{\sc iii}]$\lambda\lambda$4959,5007,
[N\,{\sc ii}]$\lambda\lambda$6548,6584, H$\alpha$, and [S\,{\sc ii}]$\lambda\lambda$6717,6731 using the stellar-continuum-subtracted data cube. 
 The detected emission lines are illustrated in the top panel of Figure~\ref{fig:fits_examples}, which shows the nuclear spectrum together with the stellar-subtracted gas spectrum and the corresponding spectral model.  No coronal emission lines are detected, consistent with the absence of prominent coronal lines in the near-infrared spectra  \cite{Rogemar_N4303}.
The line profiles were fitted with two Gaussian functions: one associated with the rotating disc component and another used to characterize the outflow component previously reported in the literature \cite{Colina99}. Kinematic constraints were adopted for emission lines from the same species, imposing the same centroid velocity and velocity dispersion ($\sigma$) within each component. In addition, the flux ratios [O\,{\sc iii}]$\lambda$5007/[O\,{\sc iii}]$\lambda$4959 and [N\,{\sc ii}]$\lambda$6583/[N\,{\sc ii}]$\lambda$6548 were constrained to their theoretical values of 2.98 and 3.06, respectively \citep{Osterbrock2006}. 
The fitting procedure started at the spaxel corresponding to the peak of the continuum emission, and subsequent fits were performed following an outward spiral loop strategy using the {\sc refit} function with a radius of 3 spaxels. In this procedure, the initial guesses for each parameter were iteratively updated using the results from neighbouring spaxels with successful fits. 
 This procedure allows the routine to preserve the spatial continuity of the fitted parameters. Since we adopted two Gaussian components, when the amplitude of one component is consistent with zero in the neighbouring spaxels, the fit generally returns a negligible amplitude for that component in the spaxel being fitted. A Gaussian component was considered detected when its fitted amplitude was at least $3\sigma$ above the residual spectrum, defined as the observed spectrum minus the best-fitting stellar population model, in spectral regions close to the corresponding emission line.  Examples of the resulting fits to the H$\beta$+[O\,{\sc iii}], H$\alpha$+[N\,{\sc ii}], and [S\,{\sc ii}] emission lines are shown in the lower panels of Figure~\ref{fig:fits_examples} for the nucleus, the blueshifted outflow, and the redshifted outflow regions. The spatial positions of these spectra relative to the nuclear continuum peak are indicated in each panel.

\subsubsection{Ionized gas distribution and kinematics}

\begin{figure*}[t]
\centering
\includegraphics[width=0.99\textwidth]{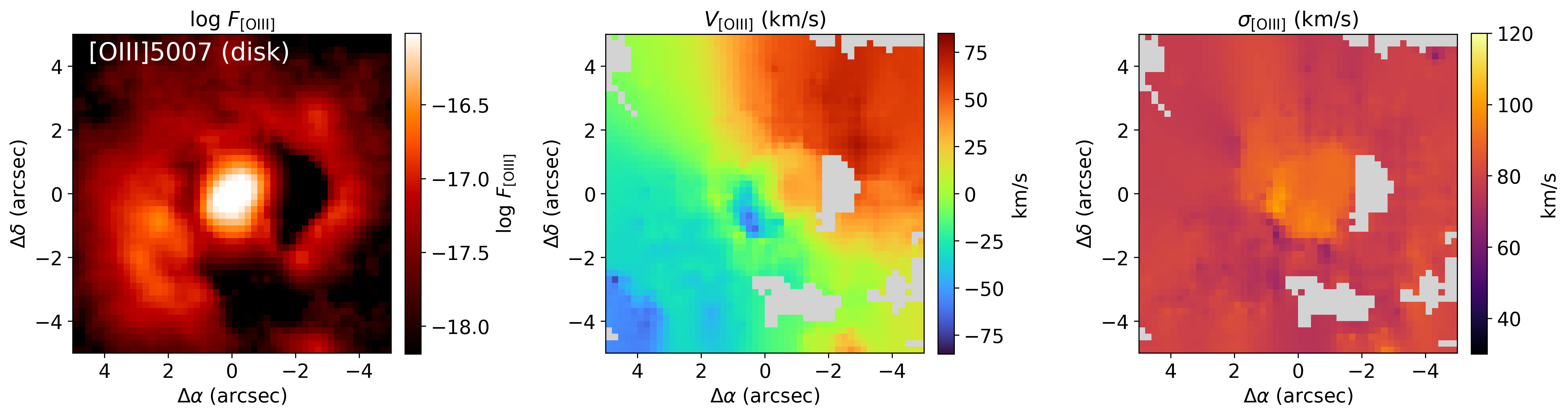}
\includegraphics[width=0.99\textwidth]{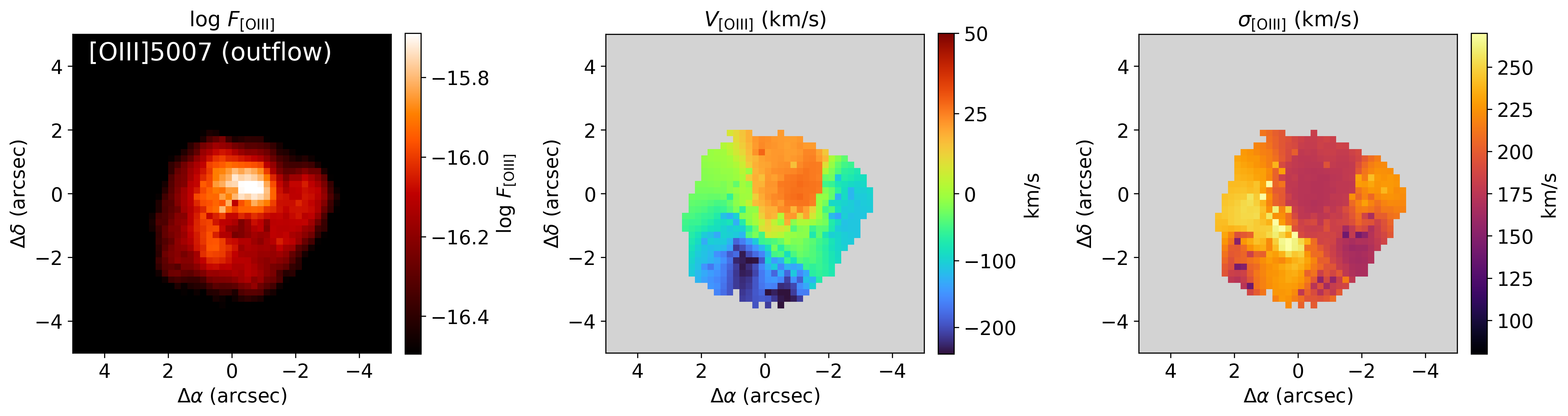}
\caption{Same as Fig.~\ref{fig:NII}, but for the [O\,III]$\lambda$5007 emission line.}
\label{fig:OIII}
\end{figure*}

The results for the distribution and kinematics of the ionized gas are shown in Fig.~\ref{fig:NII}, using [N\,II] as a representative example of a lower-ionization emission line. The corresponding results for the higher-ionization [O\,III] emission are presented in Fig.~\ref{fig:OIII}.  The ionized gas emission associated with the disc component shows a prominent nuclear peak, coincident with the nuclear super star cluster reported by Ref.~ \cite{Colina02}, as well as several emission knots distributed along the circumnuclear star-forming ring  \citep{Colina97,Colina00,Rogemar_N4303}. The gas velocity field is dominated by rotation, with the line of nodes oriented along $\Psi_0 \sim 130^\circ$, consistent with the with the stellar velocity field \citep{Rogemar_N4303}. No significant deviations from pure rotational motion are observed in the disc component.  The velocity dispersion values are overall low across the field of view, particularly in the star-forming ring, consistent with the presence of young stellar populations that are still not fully virialized within the gravitational potential of the galactic bulge. The ionized gas emission associated with the outflow component is concentrated mainly in the region interior to the circumnuclear star-forming ring. The gas velocity field shows pronounced blueshifts to the south, reaching velocities of up to $\sim -250\ \mathrm{km\ s^{-1}}$, and more modest redshifts to the north, of up to $\sim +50\ \mathrm{km\ s^{-1}}$. This velocity pattern is consistent with the presence of a bipolar outflow emerging from the nuclear region. The velocity dispersion for the outflow component is generally higher for [O\,III] than for the lower-ionization lines, with [N\,II] and [S\,II] showing similar values, while H$\alpha$ exhibits the lowest velocity dispersions in most locations.

\subsubsection{Gas excitation}

\begin{figure*}[h]
\centering
\includegraphics[width=0.99\textwidth]{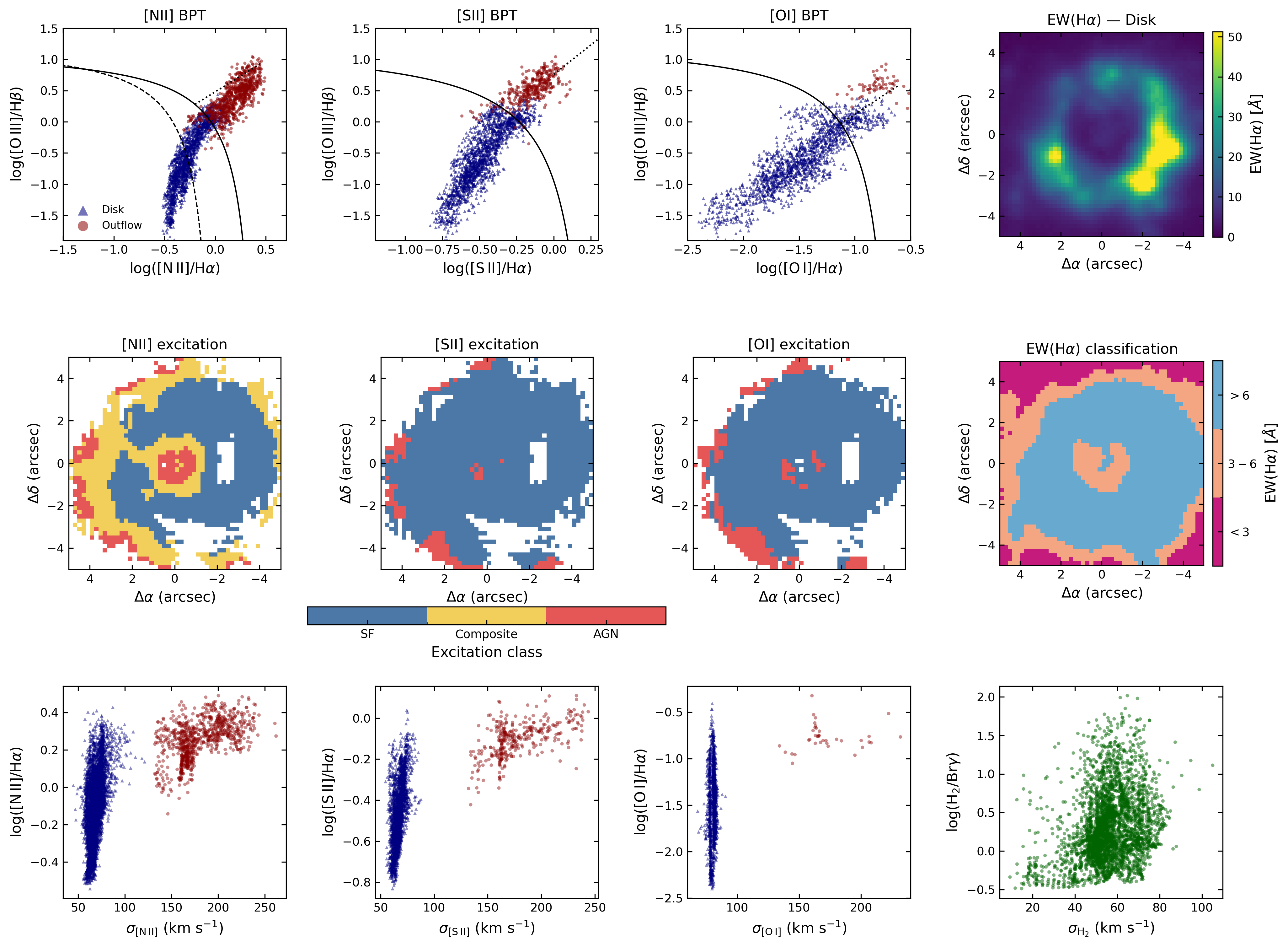}
\caption{\textbf{Emission-line diagnostics and excitation properties of NGC\,4303.}
The top row shows the [N\,{\sc ii}]-based (left), [S\,{\sc ii}]-based (middle), and [O\,{\sc i}]-based (right) BPT diagnostic diagrams for the disc and outflow components in the nuclear region of NGC\,4303. Measurements associated with the disc component are represented by blue triangles, while the outflow component is shown as red circles. The solid, dashed, and dotted lines indicate the diagnostic relations from Refs.~ \cite{Kewley01},  \cite{Kauffmann03}, and  \cite{Cid10}, respectively. The top-right panel shows the H$\alpha$ equivalent-width (EW) map for the disc component. The second row shows, from left to right, the corresponding excitation maps for the disc component derived from the [N\,{\sc ii}]/H$\alpha$, [S\,{\sc ii}]/H$\alpha$, and [O\,{\sc i}]/H$\alpha$ diagnostics, followed by the H$\alpha$ EW classification map. The excitation maps classify the spaxels into star-forming (SF), composite, and AGN-like excitation regions. The H$\alpha$ EW classification map separates the spaxels into regions with EW(H$\alpha$) $<3$~\AA, $3$--$6$~\AA, and $>6$~\AA. The outflow component is predominantly located in the AGN-ionization region in all three diagnostic diagrams; therefore, its corresponding excitation maps are not shown. The bottom row shows the [N\,{\sc ii}]/H$\alpha$, [S\,{\sc ii}]/H$\alpha$, and [O\,{\sc i}]/H$\alpha$ line ratios as a function of the velocity dispersion of the corresponding emission line, $\sigma_{\mathrm{[N\,II]}}$, $\sigma_{\mathrm{[S\,II]}}$, and $\sigma_{\mathrm{[O\,I]}}$, respectively, for both the disc and outflow components. The final panel shows the H$_2$/Br$\gamma$ ratio as a function of the H$_2$ velocity dispersion, $\sigma_{\mathrm{H_2}}$. } 
\label{fig:BPTs}
\end{figure*}

Figure~\ref{fig:BPTs} presents the emission-line diagnostic diagrams and the corresponding excitation maps for the disc and outflow components of the ionized gas in the nuclear region of NGC\,4303. The combination of the three classical BPT diagrams provides a useful assessment of the dominant ionization mechanisms in the spatially resolved gas, while the excitation maps allow us to investigate their spatial distribution. The ionized gas emission associated with the disc component is predominantly consistent with gas photoionized by young massive stars, as most of the narrow-component measurements lie in the star-forming region of the BPT diagrams. However, the [N\,{\sc ii}]-based BPT diagram reveals that some regions exhibit AGN-like excitation, both in the central region and beyond the outer radius of the star-forming ring. This behaviour is not similarly evident in the [S\,{\sc ii}]- and [O\,{\sc i}]-based diagrams, where only a very small number of disc measurements are located in the AGN-like region. These diagnostics are more sensitive to the harder ionizing spectra and partially ionized regions associated with AGN and shocks  \citep{Kewley19}. 

The [N\,{\sc ii}]/H$\alpha$ versus [O\,{\sc iii}]/H$\beta$ diagram is particularly effective at separating star-forming regions from gas requiring a harder ionizing spectrum. However, it cannot uniquely distinguish AGN ionization from emission powered by hot low-mass evolved stars (HOLMES)  \citep{Binette94,Stasinska08,Cid10}.  The equivalent width of H$\alpha$ provides an additional diagnostic in this context, since it can help distinguish between these ionization mechanisms based on the strength of the ionizing source relative to the underlying stellar continuum. In particular, weak-AGN-like emission is typically associated with EW(H$\alpha$) values of approximately $3$--$6$~\AA, whereas stronger AGN excitation generally produces EW(H$\alpha$) $>6$~\AA. In contrast, lower equivalent widths, typically below $\sim3$~\AA, can be produced by diffuse ionized gas (DIG) powered by HOLMES \citep{Cid10,Kalinova21}. 
The combined [N\,{\sc ii}] BPT and EW(H$\alpha$) analysis suggests that part of the narrow disc emission in the galaxy core could be associated with AGN ionization. However, the three diagnostics considered together do not provide unambiguous evidence for a significant contribution from AGN photoionization to the disc emission.

The outflow component exhibits distinctly harder ionization conditions than the disc (Fig.~\ref{fig:BPTs}). Its emission-line ratios systematically occupy the AGN-like regions of the standard BPT diagnostic diagrams, particularly in the [N\,{\sc ii}]-based diagram, and are spatially coincident with the regions identified as part of the outflow. This distinct excitation pattern rules out photoionization by the young stellar population as the origin of the outflow emission. Instead, the observed line ratios are consistent with excitation by the hard ionizing radiation field of the AGN, supporting an AGN-driven origin for the outflow.

 Although emission-line ratio diagnostics are not effective in separating shock-excited gas from AGN-photoionized gas, as both theoretical models occupy similar regions of the diagnostic diagrams  \citep{Dors21}, plots of line ratios versus gas velocity dispersion provide a useful complementary approach to investigating the role of shocks  \citep{Dagostino19,Zhu26}. The bottom panels of Fig.~\ref{fig:BPTs} present the optical line ratios as a function of the velocity dispersion for the disc and outflow components from MUSE data, together with the H$_2$/Br$\gamma$ ratio as a function of $\sigma_{\mathrm{H_2}}$ from SINFONI data. The disc component exhibits overall low velocity dispersions and systematically lower optical line ratios, consistent with predominantly star-forming excitation. In contrast, the outflow component shows a trend towards higher line ratios at larger velocity dispersions, suggesting an increasing contribution from shock excitation, similarly to what is observed for other nearby AGN  \citep{McElroy15,Riffel23}. Although the outflow data span relatively narrow ranges in both velocity dispersion and line ratios, this trend is consistent with a potential role for shocks in shaping the emission-line properties of the outflow.

\subsubsection{Gas extinction}

\begin{figure*}[h]
\centering
\includegraphics[width=0.6\textwidth]{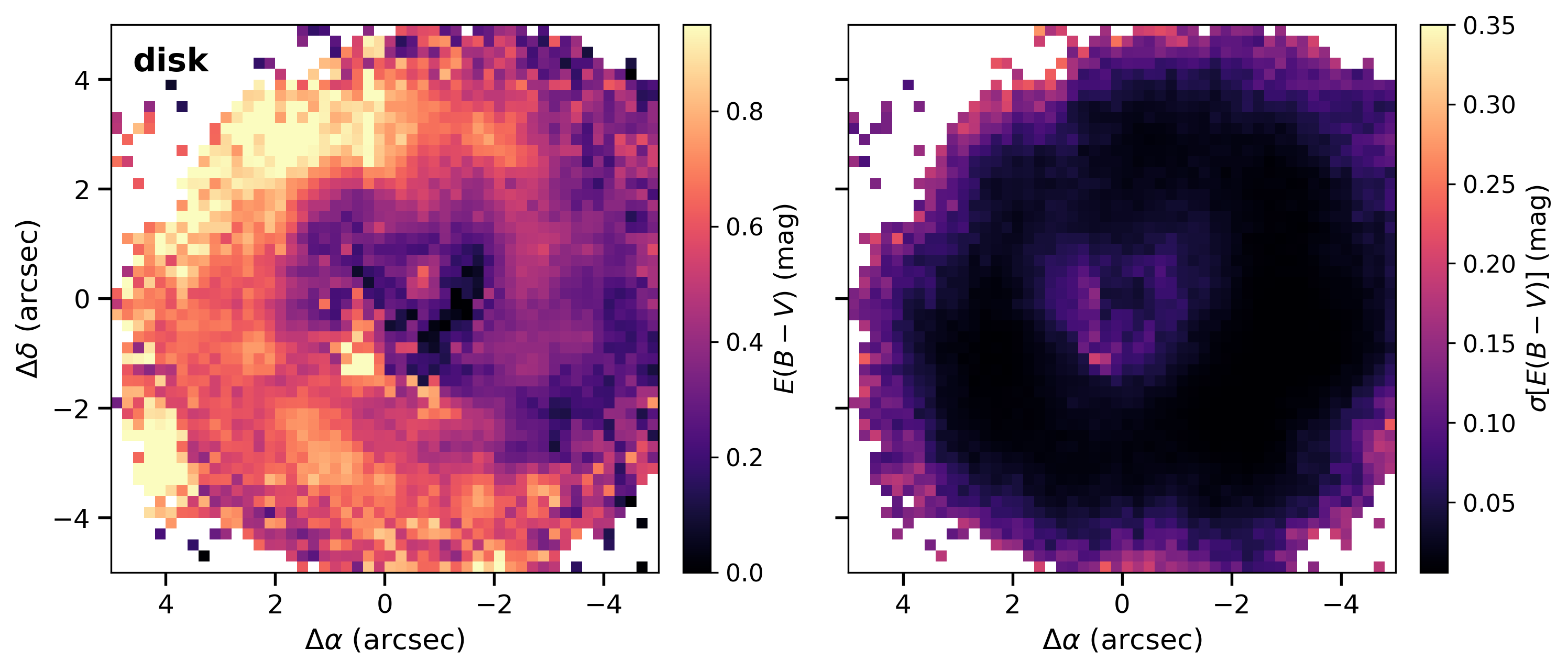}
\includegraphics[width=0.3\textwidth]{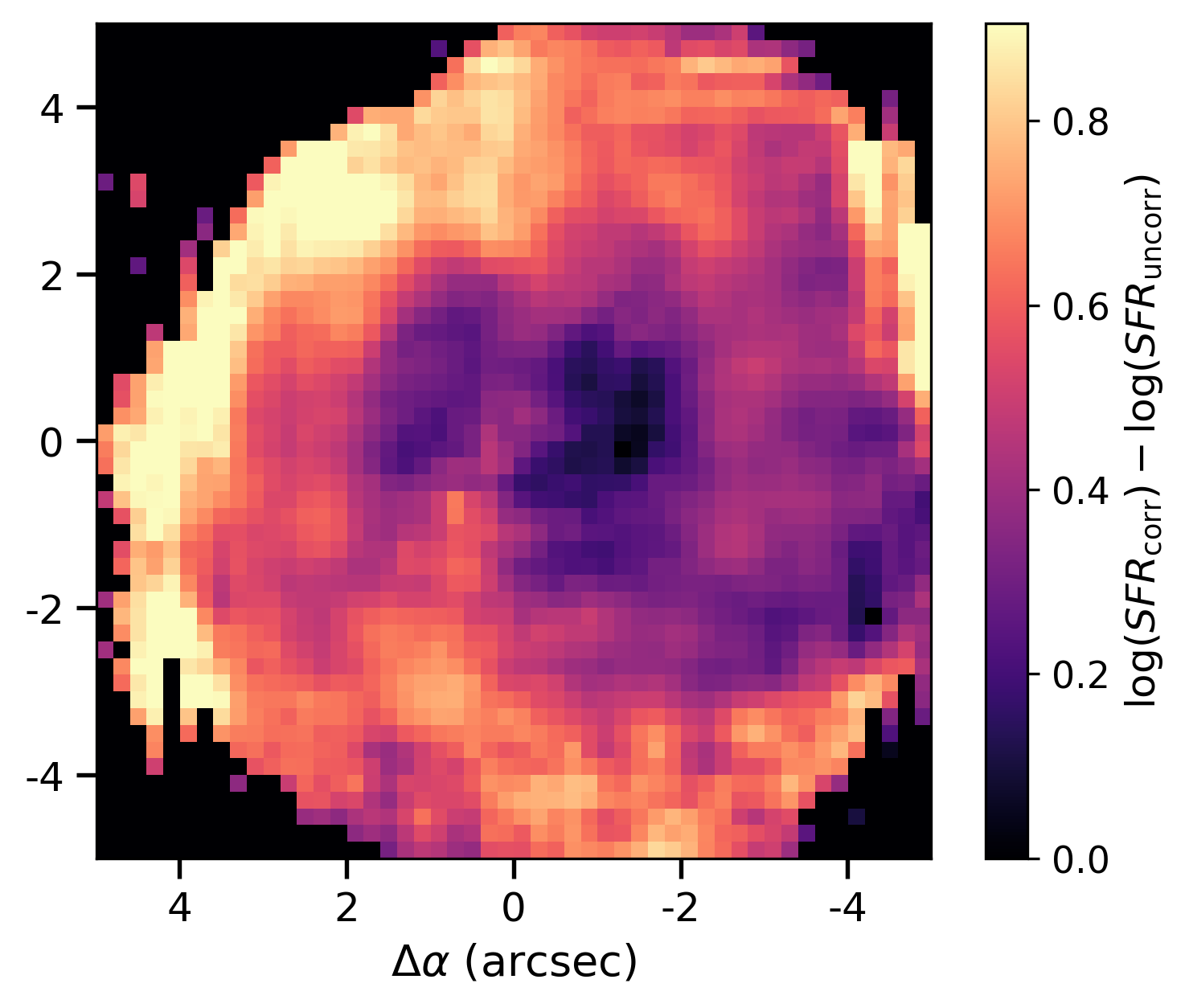}
\caption{\textbf{Extinction and its impact on the star formation rate surface density in NGC~4303.} The left panel shows the color excess $E(B-V)$ derived for the disc component from the observed H$\alpha$/H$\beta$ Balmer decrement, assuming an intrinsic ratio of 2.86. The middle panel presents the corresponding uncertainty in $E(B-V)$, while the right panel shows the difference between the extinction-corrected and uncorrected SFR densities. No systematic north--south variation in extinction is observed that could explain the spatial distribution of the suppressed star formation.}
\label{fig:extinction}
\end{figure*}

The color excess $E(B-V)$ map of the disc component is shown in Fig.~\ref{fig:extinction}. We derived $E(B-V)$ from the observed Balmer decrement, adopting the theoretical intrinsic ratio $(F_{\mathrm{H}\alpha}/F_{\mathrm{H}\beta})_{\rm int}=2.86$, expected for Case~B recombination at $T_e=10^4$~K in the low-density regime  \citep{Osterbrock2006}, and adopting $R_V=3.1$ for the CCM extinction law  \citep{ccm89}. The color excess was calculated for each spaxel as
\begin{equation}
E(B-V) \simeq 2.33\log
\left[
\frac{(F_{\mathrm{H}\alpha}/F_{\mathrm{H}\beta})_{\rm obs}}
{2.86}
\right],
\end{equation}
where $(F_{\mathrm{H}\alpha}/F_{\mathrm{H}\beta})_{\rm obs}$ is the observed Balmer decrement.

The $E(B-V)$ map of the disc component shows values ranging from approximately zero up to $\sim 1$ mag. For less than 1\% of the spaxels, the derived $E(B-V)$ values were negative and were therefore set to zero. The highest values are predominantly found at projected radii $r>3^{\prime\prime}$, where the uncertainties can exceed $0.3$ mag. This increased uncertainty is mainly associated with the larger uncertainties in the H$\beta$ flux, which becomes progressively weaker in the regions outside the CNSFR ring. Overall, the lowest $E(B-V)$ values are preferentially observed west of the nucleus, whereas the eastern side of the galaxy shows systematically higher values. The range of $E(B-V)$ values is consistent with the reddening map presented by Ref.  \cite{Rogemar_N4303}, which was derived from near-infrared emission lines. In general, the map indicates relatively low levels of extinction across the nuclear and circumnuclear disk. Furthermore, the spatial distribution of the difference between the extinction-corrected and uncorrected SFR surface densities does not show any systematic variation along the region affected by the ionized gas outflow. Thus, differential extinction is unlikely to be responsible for the observed spatial pattern of suppressed star formation.

\subsubsection{Impact of the AGN-driven outflow on star formation}

 We estimated the star formation rate (SFR; left panel of Fig.~\ref{fig:schema}) from the H$\alpha$ luminosity \cite{Kennicutt98}, with
\[
\mathrm{SFR}\,(M_{\odot}\,\mathrm{yr}^{-1}) = 7.9 \times 10^{-42} \, L_{\mathrm{H}\alpha},
\]
where $L_{\mathrm{H}\alpha}$ is the extinction-corrected H$\alpha$ luminosity in each spaxel, considering only the narrow component emission. The extinction correction was performed using the observed H$\alpha$/H$\beta$ ratio, assuming an intrinsic Balmer decrement of $(\mathrm{H}\alpha/\mathrm{H}\beta)_{\mathrm{int}} = 2.86$ \cite{Osterbrock2006} and adopting the CCM extinction law \cite{ccm89}. We estimate a SFR of $\sim2.2\times10^{-2}$\,M$_\odot$\,yr$^{-1}$ for the nuclear star cluster within the inner 1-arcsec radius, consistent with estimates derived from near-infrared data \cite{Rogemar_N4303}. The SFR map shows a clear decrease in the values measured in the southern and northern portions of the circumnuclear star-forming ring, along the direction of the outflow axis.  The JWST/MIRI F770W emission is not used as an independent SFR tracer, as it traces warm dust and does not isolate the PAH 7.7~$\mu$m feature from the continuum and other contributions. A reliable, spatially resolved PAH-based SFR estimate would require MIRI MRS IFU data to separate the PAH emission from the dust continuum and other spectral components. The MRS data would also provide access to other mid-infrared star-formation tracers, such as [Ne~II], offering an independent estimate of the SFR. In addition, such observations could help identify or rule out the presence of highly obscured star-forming regions that are not traced by the optical H$\alpha$ or near-infrared Br$\gamma$ emission. Moreover, dust emission in AGN environments can also be affected by the AGN radiation field and shocks  \cite{Haidar26}.
The observed behavior in the SFR density map suggests that star formation is being suppressed by the coupling of the AGN-driven outflow and/or AGN radiation with the interstellar medium. 

 In order to investigate whether the localized SF suppression is associated with the mechanical interaction of the outflow or with the AGN radiation field, we compared the SFR deficit with a set of diagnostics tracing the outflow kinematics, outflow strength, and gas excitation. The projected bicone was defined using a position angle of $171^\circ$, obtained from the kinematic analysis with {\sc PAFIT}, and an opening angle of $60^\circ$, adopted from the observed velocity field of the broad component. We restricted the analysis to the CNSFRs ring ($2.0^{\prime\prime} \leq r \leq 3.5^{\prime\prime}$) and considered only positions within the projected bicone. For each position, the SFR deficit was defined relative to the typical SFR surface density at the same galactocentric radius but outside the projected bicone, as
\begin{equation}
\Delta\log\Sigma_{\rm SFR}(r,\theta)
=
\log\Sigma_{\rm SFR}(r,\theta)
-
{\rm Med}[{\log\Sigma_{\rm SFR}}(r)_{\rm out}],
\end{equation}
where ${\rm Med}[{\log\Sigma_{\rm SFR}}(r)_{\rm out}]$ is the median $\log\Sigma_{\rm SFR}$ measured in spaxels outside the bicone within the corresponding radial interval. We used five radial bins across the ring and linearly interpolated the resulting median values to obtain the reference SFR surface density at each position. Thus, the deficit quantifies the reduction in SFR surface density relative to regions at comparable galactocentric radii that are not affected by the outflow.

 The MUSE spatial sampling of $0.2^{\prime\prime}$ per spaxel oversamples the seeing-limited spatial resolution, resulting in spatially correlated adjacent spaxels that cannot be considered statistically independent measurements. Therefore, we did not use the individual spaxels to assess the statistical significance of the correlations. Instead, we sampled the bicone region with circular apertures of $0.6^{\prime\prime}$ diameter, corresponding to the PSF FWHM, and separated their centers by the same distance to obtain approximately independent resolution elements. For each aperture, we calculated the mean values of $\Delta\log\Sigma_{\rm SFR}$, the outflow velocity defined as $v_{95}=|v_{\rm out}|+2\sigma_{\rm out}$  \cite{Oliveira21} as measured for the $[\mathrm{N\,II}]\lambda6583$ broad component, the $[\mathrm{N\,II}]\lambda6583$ broad-to-total flux fraction as a proxy for the outflow strength, and the excitation indicators $\log([\mathrm{N\,II}]/\mathrm{H}\alpha)$ and $\log([\mathrm{O\,III}]/\mathrm{H}\beta)$. The resulting aperture measurements are shown as black points in Figure~\ref{fig:scatter}, while the individual MUSE spaxels are shown in gray to illustrate the underlying spatial distribution.

\begin{figure}[h]
\centering
\includegraphics[width=0.48\textwidth]{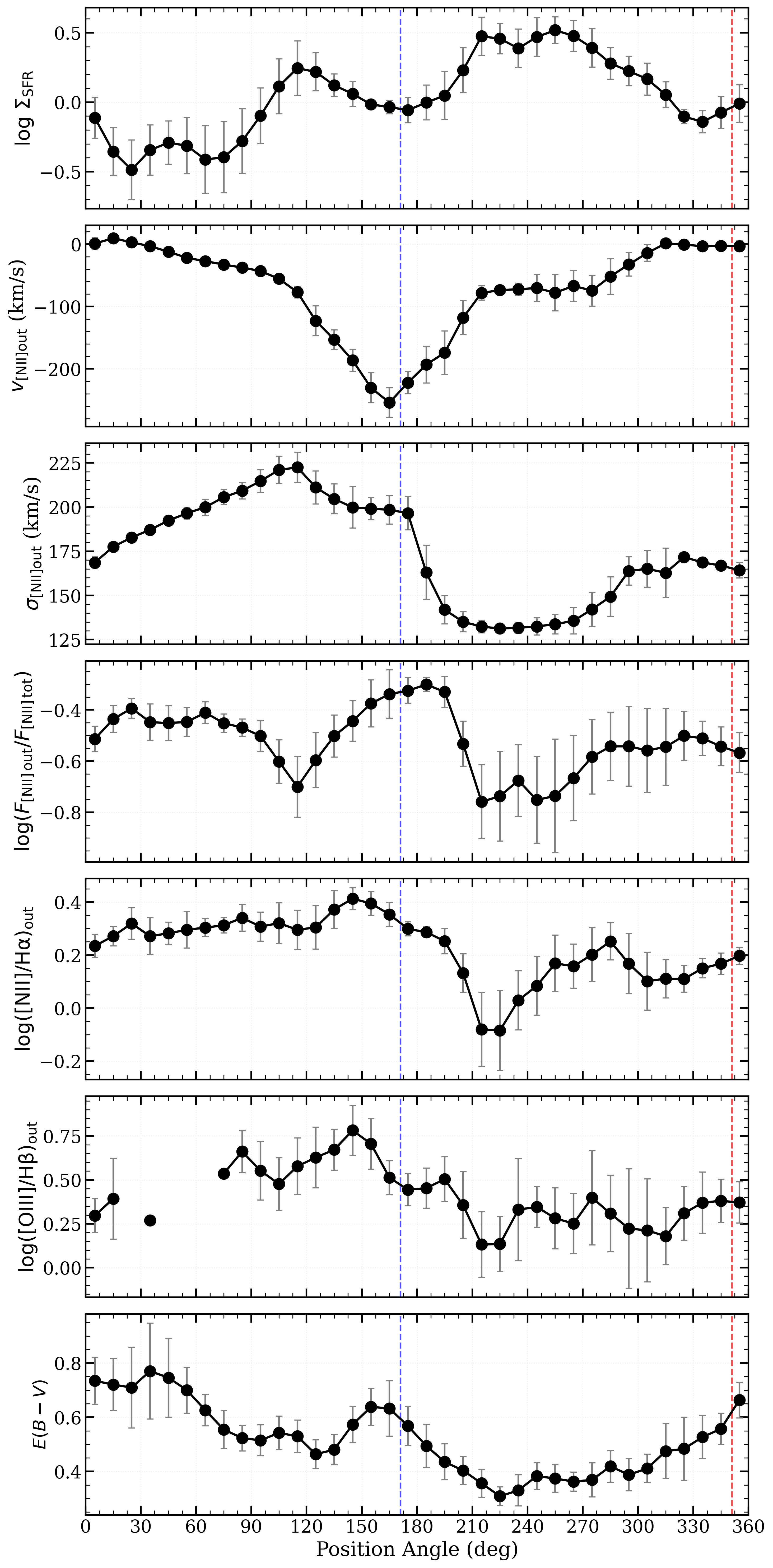}
\caption{ \textbf{Azimuthal variation of the circumnuclear gas properties.} Azimuthal profiles of the physical and kinematic properties of the ionized gas within the circumnuclear ring of NGC 4303. The vertical dashed lines indicate the position angles of the two sides of the ionized-gas bicone, with the blue and red lines corresponding to the blueshifted and redshifted sides, respectively.}
\label{fig:azimuthal}
\end{figure}

 We then quantified the correlations between the SFR deficit and each diagnostic using the Spearman rank correlation coefficient. To account for the limited number of independent resolution elements and to estimate the uncertainty of the correlation coefficient, we performed a bootstrap analysis with 10,000 resampling iterations of the aperture measurements. None of the investigated parameters shows a statistically significant correlation with $\Delta\log\Sigma_{\rm SFR}$. Although a visual trend is apparent between the SFR deficit and the outflow velocity, with larger deficits tending to occur at higher velocities, this trend is not statistically significant in the bootstrap analysis. Moreover, $v_{95}$ is affected by projection effects arising from the orientation of the outflow relative to the line of sight, which complicates the interpretation of its relation with the SFR deficit and prevents us from establishing whether the suppression is directly driven by the outflow. To complement the visualization of the spatial variation, Figure~\ref{fig:azimuthal} shows the azimuthal profiles of $\Sigma_{\rm SFR}$ and the physical and kinematic properties of the outflowing gas across the circumnuclear ring. The azimuthal variation of $\Sigma_{\rm SFR}$ does not show a clear systematic correspondence with the kinematic and excitation properties of the outflowing gas. This lack of an evident azimuthal association is consistent with the absence of statistically significant correlations between the SFR deficit and the outflow properties found in the bootstrap analysis. Overall, these results do not allow us to unambiguously distinguish whether the localized SF suppression is primarily associated with mechanical coupling of the outflow or with the AGN radiation field.

To quantify the potential impact of the AGN-driven outflow on circumnuclear star formation, we compare the mean SFR per spaxel in regions of the star-forming ring affected by the outflow with that in regions outside the outflow region. We define the circumnuclear ring as the annular region between radii of $2'' < r < 4''$, while the outflow geometry is approximated by a bicone with its symmetry axis oriented along ${\rm PA}=171.0^\circ \pm 2.2^\circ$ (estimated using the {\sc pafit} code \cite{Krajnovic2006}) and an opening angle in the range $40^\circ$--$70^\circ$. The resulting range in the SFR ratio reflects the adopted opening-angle range and should therefore be interpreted as a geometric systematic uncertainty, rather than a statistical confidence interval. The bicone geometry was defined from the outflow velocity field, independently of the observed SFR distribution. The median relative measurement uncertainty in the SFR, estimated from the H$\alpha$ flux uncertainties and the local spectral noise, is below 3\%. We find that the mean SFR per spaxel in the portion of the ring overlapping the bicone is 55--60\% of that measured outside the bicone. This range reflects the uncertainty in the adopted bicone opening angle and therefore represents a geometric systematic uncertainty, rather than a statistical uncertainty in the SFR measurements.  Using the stellar population synthesis results (Fig.~\ref{fig:SPs}), we find a small reduction ($\sim3\%$) in the contribution of stellar populations younger than 50 Myr within the outflow region, which is below the typical uncertainties of stellar population synthesis  \cite{CidFernandes14} and should therefore not be considered robust. As discussed in Section~\ref{sec:SPs}, the broad age bins adopted to mitigate degeneracies between SSPs of similar ages limit the extent to which variations in the youngest stellar populations can be isolated, particularly for the ionizing populations ($t \lesssim 10$ Myr), which are better traced by H$\alpha$ emission  \citep{Cid05,Zibetti24}.

To estimate the potential reduction in star formation associated with the outflow, we assume that, in the absence of feedback, the region of the ring overlapping the bicone would have the same mean SFR per spaxel as the region outside it. We multiply this reference value by the number of spaxels in the overlapping region to estimate the corresponding reference SFR, and subtract the observed SFR in that region to obtain the SFR deficit, $\Delta{\rm SFR}$. This approach assumes that the region outside the bicone provides a representative reference for the region inside it. However, circumnuclear rings can exhibit intrinsic azimuthal variations in star formation owing to gas inflow, bar contact points, orbital crowding, dust geometry, and differences in the evolutionary stages of individual star-forming regions  \cite{Knapen06,Mazzuca08}. Therefore, the inferred SFR deficit should be regarded as a rough estimate, as these intrinsic variations may contribute to the observed differences and prevent a unique attribution to AGN feedback.

To assess whether the local SFR deficit translates into a measurable reduction in the overall star formation activity of the circumnuclear ring, we extend the comparison to the entire annular region defined by $2'' < r < 4''$. We estimate the expected total SFR by multiplying the mean SFR per spaxel measured outside the bicone by the total number of spaxels in the ring, assuming that, in the absence of AGN feedback, the ring would have the same mean SFR surface density as the region outside the outflow. We then compare this expected value with the observed integrated SFR across the entire ring. Using this approach, we estimate an expected SFR of $(2.9$--$3.2)\times10^{-1}\,{\rm M_\odot\,yr^{-1}}$, whereas the observed integrated SFR is $(2.7\pm0.07)\times10^{-1}\,{\rm M_\odot\,yr^{-1}}$. The difference between these values implies an SFR deficit of $(2.6$--$5.7)\times10^{-2}\,{\rm M_\odot\,yr^{-1}}$.   If this level of suppression is sustained over a timescale of $\sim10$ Myr \cite{Novak11,Vantyghem14,Hickox14,Shulevski15}, the cumulative deficit in stellar mass formed within the circumnuclear ring would correspond to $(2.6$--$5.7)\times10^5\,M_\odot$. This timescale is adopted as a generic reference value from the literature and is not independently constrained for NGC 4303, nor is it derived from the AGN luminosity, black hole mass, or Eddington ratio of this source. Therefore, this result should be interpreted as an illustrative scaling of the potential impact of feedback, rather than a measurement of the stellar mass actually prevented from forming during a single AGN episode. The duration of an AGN episode also need not coincide with the age of the current outflow or the timescales over which molecular clouds respond to feedback and H$\alpha$ traces recent star formation. Although the observed suppression is modest and localized, cosmological simulations indicate that repeated AGN feedback cycles can cumulatively reduce the stellar mass growth of galaxies by up to several $10^9$--$10^{10}\,M_\odot$, helping reproduce the observed galaxy population \cite{Beckmann17,Scharre24,Harrison24}.

\subsection{ALMA observations}

We use observations of NGC\,4303 obtained with the Atacama Large Millimeter/submillimeter Array (ALMA) in Band~6, covering wavelengths between 1376--1388\,$\mu$m and targeting the CO(2--1) rotational transition at a rest frequency of 230.538\,GHz.   To the best of our knowledge, these ALMA observations have not been previously published. These data trace the cold molecular interstellar medium, providing a complementary view of both the distribution and kinematics of the molecular gas across the galaxy.

\begin{figure*}[t]
\centering
\includegraphics[width=0.99\textwidth]{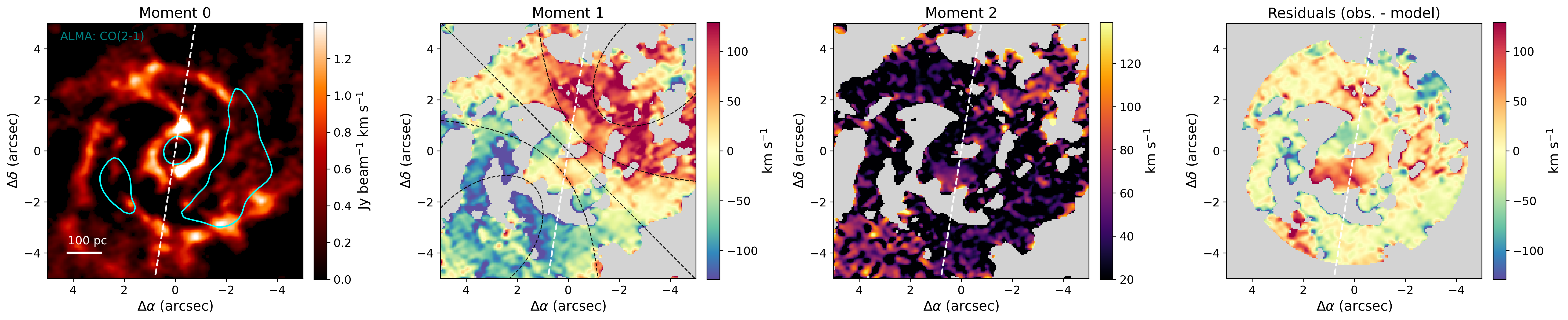}
\caption{\textbf{Cold molecular-gas distribution and kinematics in the nuclear region of NGC\,4303.}
From left to right, the panels show the moment 0, 1, and 2 maps of the CO(2–1) emission from ALMA observations of the central region of NGC\,4303, followed by the residual velocity map obtained by subtracting the rotating disc model from the observed velocity field.  The cyan contours in the left panel delineate the regions with the highest star-formation rates, as identified in Fig.~\ref{fig:schema}. The dashed white lines indicate the orientation of the bipolar outflow, while the dashed black contours overlaid on the moment 1 map represent the isovelocity contours of the rotating disc model, ranging from $-100$ to $100\,\mathrm{km\,s^{-1}}$ in steps of $50\,\mathrm{km\,s^{-1}}$.
The moment 0 map reveals a small-scale molecular ring surrounding the nucleus, together with patchy spiral structures distributed across the inner region. The moment 1 map is dominated by disc rotation, although some deviations from pure rotation are present in the inner ring. The residual map reveals redshifted velocity residuals exceeding $50\,\mathrm{km\,s^{-1}}$ in the southern region of the inner ring. In the same region, the moment 2 map shows a slight enhancement in velocity dispersion, which may indicate an interaction between the ionized-gas outflow and the molecular gas in the disc.}
\label{fig:ALMA}
\end{figure*}

The observations were carried out on 2024 May 31 as part of project 2023.1.01182.S (PI: E. Schinnerer), with a total on-source integration time of 1336\,s. The dataset was retrieved directly from the ESO Science Portal and consists of a primary-beam-corrected spectral cube produced with the standard ALMA reduction pipeline. The data were processed using CASA v6.5.4.9 and pipeline version 2023.1.0.124. Imaging was performed with the \texttt{tclean} task in \texttt{specmode=`cube'} using Briggs weighting with a robust parameter of 0.5 and the \texttt{auto-multithresh} masking algorithm. The final cube has an angular resolution of $\sim0.27''$. The final cube is primary-beam corrected and provided in units of Jy\,beam$^{-1}$.

The CO(2--1) results, shown in Fig.~\ref{fig:ALMA}, trace the reservoir of cold molecular gas available for star formation in the central region of NGC\,4303. The integrated flux distribution reveals a nuclear ring with an outer radius of $\sim1$ arcsec ($\sim75$ pc), elongated along the major axis of the galaxy, together with patchy spiral arms extending to larger scales. The molecular gas emission is observed encasing regions of ionized gas emission (Fig.~\ref{fig:inner}), suggesting that the cold molecular gas has been significantly depleted in the active star-forming regions as a consequence of gas consumption and heating associated with recent star formation. No significant CO(2--1) emission is detected inside the inner ring, indicating that the molecular gas in the nuclear region has likely been depleted or heated by the combined effects of the AGN and the nuclear star cluster.

 The CO(2--1) moment 1 map shows blueshifted velocities to the southeast and redshifted velocities to the northwest, consistent with the overall rotation of the galactic disc; additionally, redshifted emission components are detected south of the inner ring, spatially coincident with the region of highest velocity dispersion. To characterise the velocity field, we fitted the observed moment 1 map by an analytical rotating-disc model assuming circular orbits in the galactic plane  \cite{Bertola91}, whose resulting residual map (right panel of Fig.~\ref{fig:ALMA}) reveals systematic deviations from pure rotation south of the nucleus, within the inner ring, where redshifted residuals exceed $50\,\mathrm{km\,s^{-1}}$. We interpret these signatures as kinematic evidence for an interaction between the ionized-gas outflow and the cold molecular gas in the disc: specifically, the far wall of the biconical ionized outflow (Fig.~\ref{fig:schema}) appears to intersect the galactic plane, driving turbulence into the molecular gas, while also potentially heating the surrounding medium, suppressing cloud collapse, and dissociating the cold molecular component, further supporting localized star formation suppression in the circumnuclear region.

\subsection{VLT SINFONI observations}

\begin{figure*}[h]
\centering
\includegraphics[width=0.99\textwidth]{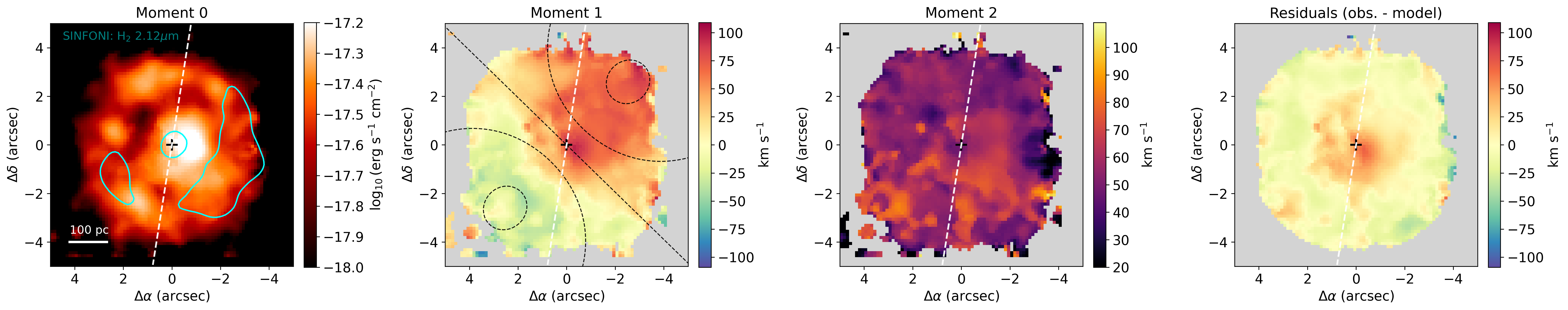}
\caption{\textbf{Hot molecular-gas distribution and kinematics in the nuclear region of NGC\,4303.}
From left to right, the panels show the moment 0, 1, and 2 maps of the H$_2$ 2.12\,$\mu$m emission obtained from \textit{VLT/SINFONI} observations of the central region of NGC\,4303, followed by the residual velocity map obtained by subtracting the rotating disc model from the observed velocity field. The cyan contours delineate the regions with the highest star-formation rates (Fig.~\ref{fig:schema}). The dashed white lines indicate the orientation of the bipolar outflow, while the dashed black contours overlaid on the moment 1 map represent the isovelocity contours of the rotating disc model, ranging from $-50$ to $50\,\mathrm{km\,s^{-1}}$ in steps of $25\,\mathrm{km\,s^{-1}}$. The moment 0 map shows that the strongest hot molecular-gas emission is concentrated east of the nucleus, interior to the circumnuclear molecular ring traced by the CO(2--1) emission. The H$_2$ emission associated with the star-forming ring is also slightly enhanced north and south of the nucleus relative to the east and west, in contrast to the distribution of the ionized gas. The moment 1 map is dominated by disc rotation, while the moment 2 map shows localized enhancements in velocity dispersion, mainly south of the nucleus. The residual map shows redshifted velocities, most prominently in the nuclear region and extending slightly south of the nucleus. These results suggest that the hot molecular gas is kinematically disturbed by the outflow.}
\label{fig:SINFONI}
\end{figure*}

To explore the distribution and kinematics of the hot molecular gas ($T\gtrsim1000$ K) in the circumnuclear region of NGC\,4303, we use VLT/SINFONI K-band integral-field observations covering the H$_2$\,1--0\,S(1) emission line at 2.12\,$\mu$m.  These data were previously presented and analysed by Ref.~ \cite{Rogemar_N4303} to characterize the excitation conditions and kinematics of the molecular gas and to investigate the origin of its emission, while Ref.~ \cite{Dametto19} used the same observations to study the stellar populations in the nuclear region. These studies reveal a complex interplay between star formation, excitation mechanisms, and gas dynamics in the circumnuclear region of NGC~4303. The different spatial distributions of the ionized, and molecular gas, together with the diagnostic diagrams, suggest that star formation, AGN photoionization, and shocks coexist within the galaxy's central region. The overall kinematics is dominated by rotation, while the central line broadening provides evidence for an outflow, although the available signal-to-noise ratio prevents us from reliably tracing its extranuclear component. The near-infrared light of NGC 4303 is dominated by an old stellar population ($t > 2$~Gyr) associated with the bulge, while intermediate-age populations ($50$~Myr $< t \leq 2$~Gyr) are prominent in nuclear and spiral arm-like structures, and young populations ($t \leq 50$~Myr) are concentrated in a nuclear blob and the circumnuclear star-forming ring. In addition, the age distribution of the ionizing stellar clusters across the ring does not reveal a simple, coherent age sequence, suggesting a more complex star-formation history. 

A detailed description of the observations and data reduction procedures is presented in Ref.~ \cite{Rogemar_N4303}. The data were obtained during ESO period 82B (February 2009), using a plate scale of $0.125'' \times 0.250''$\,pixel$^{-1}$ and covering a field of view of $\sim9.25'' \times 9.25''$. The total on-source integration time was 2400\,s, achieving a seeing-limited spatial resolution of $\sim0.5''$. The data were reduced and calibrated using the standard ESO \texttt{esorex} pipeline (version 3.8.3), together with custom IDL routines for telluric and flux calibration. Standard reduction procedures, including dark subtraction, flat-fielding, detector linearity correction, geometrical distortion correction, wavelength calibration, sky subtraction, and cube reconstruction, were applied to the individual exposures before combining them into the final data cube.

The results for the distribution and kinematics of the hot molecular gas are presented in Fig.~\ref{fig:SINFONI}.  The H$_2$ emission provides a complementary view of the molecular gas to that obtained from the CO emission, tracing the hot molecular component that is not directly probed by the cold molecular gas traced by ALMA, while also complementing the ionized-gas properties revealed by the MUSE observations. The H$_2$ flux map shows a peak of emission slightly displaced westward from the nucleus, together with enhanced emission along the circumnuclear star-forming ring. However, in contrast to the ionized gas emission, where the brightest star-forming regions are predominantly located on the eastern and western sides of the ring, the hot molecular gas emission is more intense towards the north and south/southeast of the nucleus, along a direction similar to that observed for the ionized gas outflow. In these regions, the H$_2$ emission is likely enhanced by heating from AGN-related X-rays and/or shocks associated with the ionized outflow \cite{Hollenbach89,Maloney96,Rogemar_NIFSsurveyI}.  As for the cold molecular gas, the velocity field of the hot molecular gas is dominated by rotation, although some deviations from pure rotation are evident in the residual map. These deviations are consistent with those reported in Ref.  \cite{Rogemar_N4303}, with redshifted velocities relative to the rotating-disc model, particularly in the nuclear region and extending south of the nucleus. This suggests that the molecular gas may be perturbed by the ionized-gas outflow, consistent with the scenario proposed above for the cold molecular gas.

\begin{figure}[t]
\centering
\includegraphics[width=0.47\textwidth]{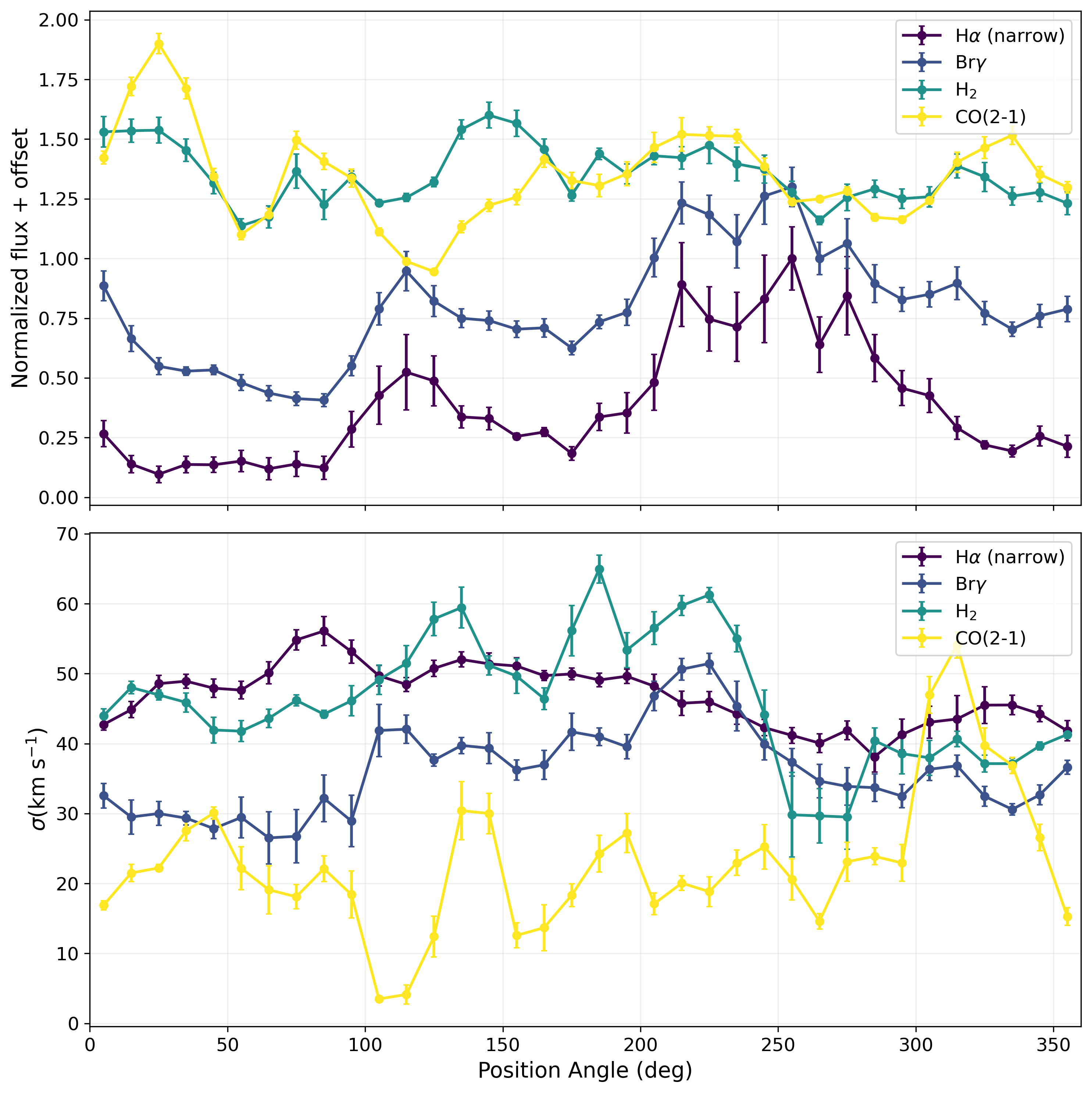}
\caption{\textbf{Comparison of azimuthal flux and velocity-dispersion profiles along the circumnuclear ring of NGC\,4303.}
The top panel shows the normalized azimuthal profiles of the H$\alpha$, Br$\gamma$, H$_2$, and CO(2--1) emission measured along the circumnuclear ring as a function of position angle. Each flux profile is normalized to its maximum value and vertically offset for clarity. The bottom panel shows the corresponding $\sigma$ profiles for the same gas tracers, corrected for instrumental broadening. The ALMA and SINFONI data were spatially degraded to match the angular resolution of the MUSE observations, before the extraction of the profiles.}
\label{fig:azimuthal_profiles}
\end{figure}

To further compare the properties of the different gas phases, we constructed azimuthal profiles of the flux and velocity dispersion along the CNSFRs ring, as shown in Fig.~\ref{fig:azimuthal_profiles}. Before extracting the profiles, the \textit{SINFONI} and ALMA data were degraded to match the angular resolution of the \textit{MUSE} observations. The flux profiles were obtained by integrating the emission within the radial range between $2.0$ and $3.5$ arcsec in $10^\circ$ position-angle bins, while the $\sigma$ profiles were calculated as the mean value within each azimuthal bin. The H$\alpha$ and Br$\gamma$ profiles are remarkably similar, both in flux and $\sigma$, consistent with only the narrow Br$\gamma$ component being detected along the circumnuclear ring, where the signal-to-noise ratio is insufficient to reliably detect the fainter broad component, which is detected in the nuclear region \cite{Rogemar_N4303}. In contrast, the H$_2$ and CO(2--1) emission show flatter azimuthal profiles. However, as seen in Figs.~\ref{fig:SINFONI} and \ref{fig:ALMA}, both tracers present relatively weak emission along the circumnuclear ring, particularly CO(2--1), as the CNSFR ring lies in an area with very faint CO emission. The H$_2$ velocity dispersion is comparable to that of the ionized gas, with a slight increase towards the southern side of the nucleus, whereas the CO velocity dispersion is overall lower and remains nearly constant with position angle.

\section*{Data availability}
All data used in this paper are publicly available from the databases and archives mentioned throughout the text.


\bibliography{paper}


\backmatter

\bmhead{Acknowledgements}

The author acknowledges the support from the Conselho Nacional de Desenvolvimento Científico e Tecnológico (CNPq; Projects 303450/2022-3, and 403398/2023-1), the Coordenação de Aperfeiçoamento de Pessoal de Nível Superior (CAPES; Project 88887.894973/2023-00), and Fundação de Amparo à Pesquisa do Estado do Rio Grande do Sul (FAPERGS; Project 25/2551-0002765-9). The author acknowledges the use of AI tools: DeepSeek for code debugging and ChatGPT for improving the grammatical consistency and clarity of selected sentences, and Gemini for aesthetic and visual improvements to the schematic representation shown in Fig.~\ref{fig:schema}. 
The author retains full responsibility for all content presented in the article.



\end{document}

%% file: artdef.tex
\newcommand\natast{\sl NatAst}%
\newcommand\aj{\sl AJ}%
\newcommand\actaa{\sl Acta Astron.}%
\newcommand\araa{\sl ARA\&A}%
\newcommand\apj{\sl ApJ}%
\newcommand\apjl{\sl ApJ}%
\newcommand\apjs{\sl ApJS}%
\newcommand\ao{\sl Appl.~Opt.}%
\newcommand\apss{\sl Ap\&SS}%
\newcommand\aap{\sl A\&A}%
\newcommand\aapr{\sl A\&A~Rev.}%
\newcommand\aaps{\sl A\&AS}%
\newcommand\azh{\sl AZh}%
\newcommand\baas{\sl BAAS}%
\newcommand\caa{\sl Chinese Astron. Astrophys.}%
\newcommand\cjaa{\sl Chinese J. Astron. Astrophys.}%
\newcommand\icarus{\sl Icarus}%
\newcommand\jcap{\sl J. Cosmology Astropart. Phys.}%
\newcommand\jrasc{\sl JRASC}%
\newcommand\memras{\sl MmRAS}%
\newcommand\mnras{\sl MNRAS}%
\newcommand\na{\sl New A}%
\newcommand\nar{\sl New A Rev.}%
\newcommand\pra{\sl Phys.~Rev.~A}%
\newcommand\prb{\sl Phys.~Rev.~B}%
\newcommand\prc{\sl Phys.~Rev.~C}%
\newcommand\prd{\sl Phys.~Rev.~D}%
\newcommand\pre{\sl Phys.~Rev.~E}%
\newcommand\prl{\sl Phys.~Rev.~Lett.}%
\newcommand\pasa{\sl PASA}%
\newcommand\pasp{\sl PASP}%
\newcommand\pasj{\sl PASJ}%
\newcommand\qjras{\sl QJRAS}%
\newcommand\rmxaa{\sl Rev. Mexicana Astron. Astrofis.}%
\newcommand\skytel{\sl S\&T}%
\newcommand\solphys{\sl Sol.~Phys.}%
\newcommand\sovast{\sl Soviet~Ast.}%
\newcommand\ssr{\sl Space~Sci.~Rev.}%
\newcommand\zap{\sl ZAp}%
\newcommand\nat{\sl Nature}%
\newcommand\iaucirc{\sl IAU~Circ.}%
\newcommand\aplett{\sl Astrophys.~Lett.}%
\newcommand\apspr{\sl Astrophys.~Space~Phys.~Res.}%
\newcommand\bain{\sl Bull.~Astron.~Inst.~Netherlands}%
\newcommand\fcp{\sl Fund.~Cosmic~Phys.}%
\newcommand\gca{\sl Geochim.~Cosmochim.~Acta}%
\newcommand\grl{\sl Geophys.~Res.~Lett.}%
\newcommand\jcp{\sl J.~Chem.~Phys.}%
\newcommand\jgr{\sl J.~Geophys.~Res.}%
\newcommand\jqsrt{\sl J.~Quant.~Spec.~Radiat.~Transf.}%
\newcommand\memsai{\sl Mem.~Soc.~Astron.~Italiana}%
\newcommand\nphysa{\sl Nucl.~Phys.~A}%
\newcommand\physrep{\sl Phys.~Rep.}%
\newcommand\physscr{\sl Phys.~Scr}%
\newcommand\planss{\sl Planet.~Space~Sci.}%
\newcommand\procspie{\sl Proc.~SPIE}%